\documentclass[aps,prl,twocolumn,superscriptaddress]{revtex4-2}
\usepackage{epsf,graphicx}
\usepackage{amssymb}
\usepackage{amsmath}
\usepackage{latexsym,bm,array,amsfonts,multirow}
\usepackage{color}
\usepackage{ulem}
\usepackage{epstopdf}
\usepackage{orcidlink}
\usepackage{comment}
\usepackage{hyperref}

\begin{document}
 \title{ Microscopic mechanism for itinerant
 altermagnetism
 	 }

	\author{Qiong Qin}
	\affiliation{New Cornerstone Science Laboratory, Department of Physics, School of Science, Westlake University, Hangzhou 310024, Zhejiang, China}

\author{Congjun Wu}
\email[]{wucongjun@westlake.edu.cn}
\affiliation{New Cornerstone Science Laboratory, Department of Physics, School of Science, Westlake University, Hangzhou 310024, Zhejiang, China}
\affiliation{Institute for Theoretical Sciences, Westlake University, Hangzhou 310024, Zhejiang, China}
\affiliation{Key Laboratory for Quantum Materials of Zhejiang Province, School of Science, Westlake University, Hangzhou 310024, Zhejiang, China}
\affiliation{Institute of Natural Sciences, Westlake Institute for Advanced Study, Hangzhou 310024, Zhejiang, China}

\begin{abstract}
Motivated by recent experimental studies of the altermagnetic metal AV$_2$Se$_2$O, we propose a microscopic mechanism for itinerant altermagnetism, in which the inter-sublattice
antiferromagnetic superexchange interaction plays an essential role. Using stochastic series expansion (SSE) quantum Monte Carlo simulations, we demonstrate that the emergence of altermagnetic correlations is accompanied by Curie--Weiss magnetic susceptibility in the
off-critical regime and finite compressibility, indicating a metallic altermagnetic state. 
In the critical regime, the altermagnetic correlation exhibits an exponential temperature dependence, consistent with the development of long-range altermagnetic order only at zero temperature. 
By introducing anisotropic superexchange interactions, we further demonstrate a two-dimensional Ising-like altermagnetic transition, where the spin-dependent Fermi surface, spin-dependent charge correlations, and characteristic altermagnetic symmetry can be directly identified. 
Furthermore, strong inter-sublattice repulsion 
interactions can induce orbital order at intermediate temperatures, accompanied by a possible metal--insulator transition. 
These results establish a strong-coupling framework for understanding
the emergence of itinerant altermagnetism in correlated
electron systems.
\end{abstract}
\maketitle

\noindent
\textbf{Introduction}\\ Altermagnetism, a form of unconventional magnetism \cite{Wu2004,Wu2007a}, has attracted considerable attention \cite{Ahn2019,Smejkal2022,Ouassou2023,Bai2023,Jin2024,Zhou2024,Sato2024,Ghorashi2024,Liao2024,Das2024,Lu2024a,Liu2024d,Lee2024,Liu2024e,McClarty2024,Ding2024,Amin2024,Pupim2025,Jiang2025,Zhang2025,Duan2025,Urru2025,Lin2025,Consoli2025,Chen2025,Gu2025,Song2025,Yang2025,Yang2026PRL,Li2026PRL,Long2026,Qin2026,Cheng2026PRM}
in condensed matter physics. 
It combines key characteristics of ferromagnetism and antiferromagnetism, exhibiting spin-split electronic bands and spin-polarized Fermi surfaces while maintaining zero net magnetization. These distinctive properties offer promising opportunities for high-frequency spintronic applications and the control of spin-dependent transport. In particular, understanding itinerant altermagnetism in metallic systems is important not only for elucidating the interplay between itinerant electrons and unconventional magnetic order \cite{Hertz1976,Moriya1973,Hirsch1989,Millis1993,Li2014,Murata1972}, but also for extending the study of itinerant magnetism beyond conventional ferromagnetic and antiferromagnetic orders.

In recent years, the discovery of the AV$_2$Se$_2$O family \cite{Jiang2025,Wang2025atom,Yang2026kv2se2o,Zhang2025,Gu2026real,Mu2026direct,Liu2026,Li2026pressure,Sun2026SC,Yang2026observation,Xie2026gtype,Fu2026atomic}, representing a class of metallic altermagnetic materials, has provided a promising platform for investigating itinerant altermagnetism. Recent experimental studies of KV$_2$Se$_2$O \cite{Jiang2025,Yang2026kv2se2o,Wang2025atom,Gu2026real} have revealed a spin-polarized quasi-one-dimensional Fermi surface, possible spin-density-wave order at low temperatures, and signatures of surface altermagnetism. In RbV$_2$Se$_2$O \cite{Mu2026direct}, various forms of spin-lattice, spin-valley, spin-momentum, and spin-stripe locking have also been reported. Furthermore, the related systems CsCr$_2$S$_2$O  \cite{Liu2026} exhibit signatures of a metal--insulator transition, while a possible superconducting transition has also been suggested \cite{Li2026pressure,Sun2026SC}. These intriguing phenomena highlight the rich interplay between itinerant electrons and unconventional magnetic order in these materials. Therefore, establishing the microscopic mechanism underlying itinerant altermagnetism and understanding its connection to these exotic electronic and magnetic properties are important open questions.

Although several studies have investigated the microscopic mechanisms underlying altermagnetism in realistic materials \cite{Lin2026,Leeb2024,Zhu2025,Durrnagel2025,Kaushal2025,Jasmin2026}, most existing investigations have primarily relied on electronic-structure calculations, such as density functional theory (DFT), and weak-coupling approaches, including mean-field theory and renormalization-group analyses. Consequently, the role of strong electronic correlations in the formation and stabilization of altermagnetic metallic phases remains largely unexplored, highlighting the need for systematic investigations using nonperturbative methods.

Motivated by these considerations, we propose a minimal microscopic model for altermagnetic metals, which may capture the essential mechanism underlying the formation of altermagnetism in the AV$_2$Se$_2$O family. Considering the quasi-one-dimensional electronic dispersion in these systems, we employ stochastic series expansion (SSE) quantum Monte Carlo simulations \cite{Beard1996,Sengupta2002,Syljuasen2002,Xu2015,Morath2016,Cualuguaru2026mixed} in two dimensions to investigate the correlated properties. Our results demonstrate the emergence of altermagnetic order at zero temperature, while the critical regime exhibits an exponential growth of the altermagnetic correlation length. In the metallic regime, the charge compressibility remains finite, and the Curie--Weiss behavior of the antiferromagnetic susceptibility suggests the existence of a Curie--Weiss metallic state. Additionally, the inter-sublattice Coulomb interaction can induce orbital order at intermediate temperatures and may drive a metal--insulator transition. Furthermore, by introducing an anisotropic inter-sublattice antiferromagnetic interaction, we investigate spontaneous symmetry breaking associated with altermagnetism. The resulting spin--sublattice locking, spin-dependent Fermi surface, and spin-dependent charge correlations all reflect the characteristic altermagnetic symmetry.

\vspace{10pt}
\noindent
\textbf{Model Analysis}\\
As a representative member of the AV$_2$Se$_2$O family, KV$_2$Se$_2$O contains two types of V sublattices, labeled A and B, with the $d_{xy}$, $d_{xz}$, and $d_{yz}$ orbitals contributing predominantly to the electronic states near the Fermi energy. 
The $d_{xy}$ orbital is nearly singly occupied (i.e., close to half-filling) and relatively localized, giving rise to a nearly flat band with only a small Fermi pocket. 
By contrast, the $d_{xz}$ and $d_{yz}$ orbitals are approximately quarter-filled and highly itinerant.
The localized $d_{xy}$ orbitals develop a strong inter-sublattice antiferromagnetic superexchange interaction $J^{xy}_{AB}$ through $\sigma$-type bonding. 
Meanwhile, the intra-atom Hund coupling favors spin alignment between the $d_{xy}$ and $d_{xz}$ ($d_{yz}$) orbitals on the same site. 
In the strong-$J^{xy}_{AB}$ limit, as detailed in the Supplementary Materials, the localized $d_{xy}$ orbitals can be integrated out, yielding an effective antiferromagnetic interaction between the itinerant $d_{xz}$ and $d_{yz}$ orbitals on different sublattices.

\begin{figure}[t]
	\begin{center}
		\includegraphics[width=8cm]{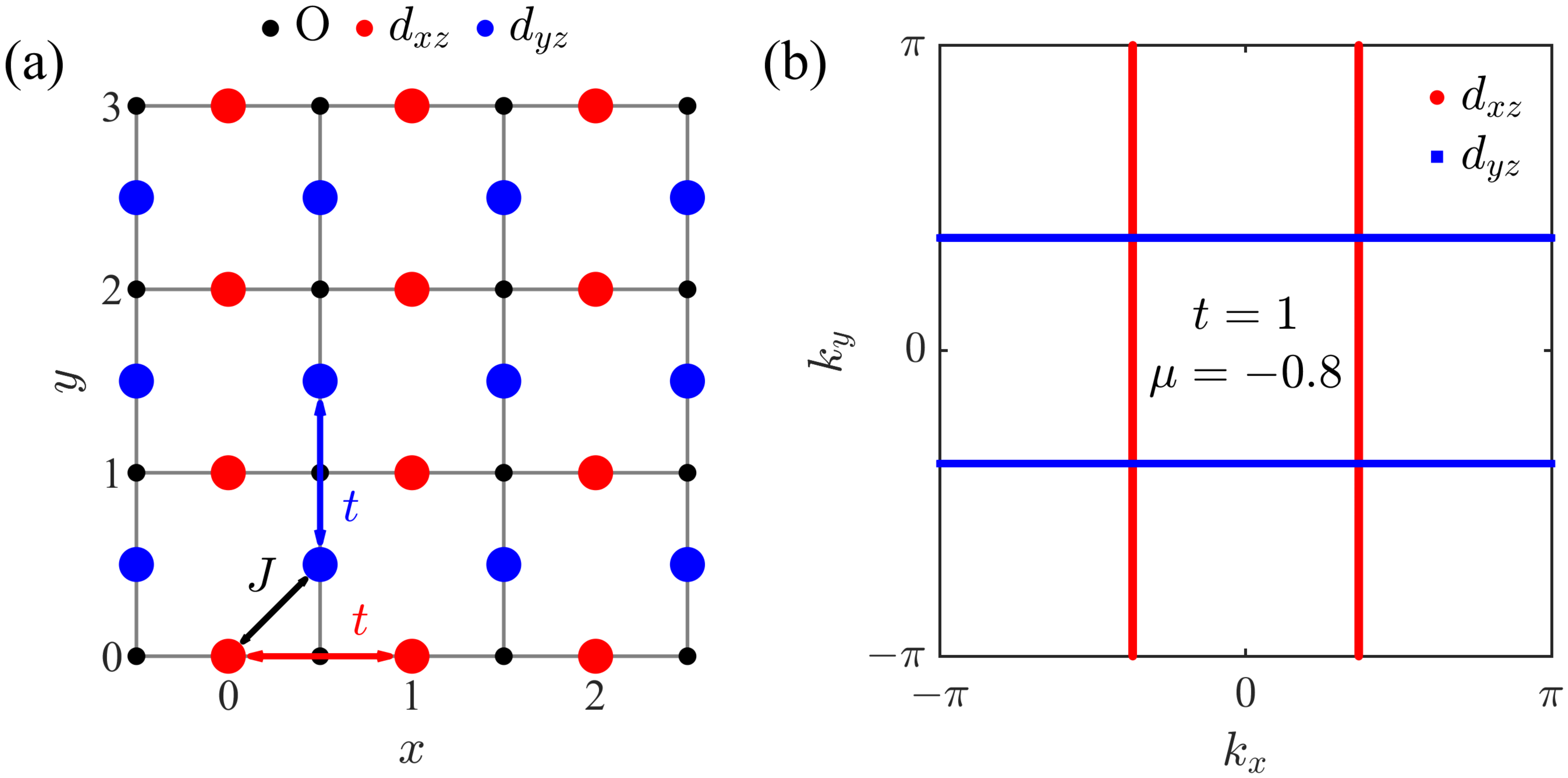}
	\end{center} 
	\caption{ \textbf{Model setting.}
		\textbf{a} Schematic illustration of the model, where the positions
		of oxygen atoms and the $d_{xz}$ and $d_{yz}$ orbitals of vanadium atoms are indicated.
		The hopping is quasi-one-dimensional within each sublattice, while
		the antiferromagnetic superexchange interaction acts between
		different sublattices.
		\textbf{b} Corresponding spin-degenerate Fermi surfaces originating from different
		orbitals, where 
        $\mu=-0.8$, yielding the electron density	$n\approx1$ in the normal state.
		}
	\label{fig1}
\end{figure}

As illustrated in Fig.~\ref{fig1}(a), the oxygen atoms located at the crossing points facilitate the dominant hopping of the $d_{xz}$ orbital along the $x$ direction on sublattice A, combined with the direct hybridization, making its hopping amplitude significantly larger than that along the $y$-direction. 
The latter involves an indirect hopping process mediated by Se 
$p$-orbitals located below the V-O plane. 
Similarly, the $d_{yz}$ orbital on sublattice B exhibits dominant hopping along the $y$ direction. 
In the extreme quasi-one-dimensional limit, we set the hopping amplitudes along the weaker transverse directions to zero.

We will focus on the quasi-1D bands of $d_{xz}$ and $d_{yz}$-orbitals, as shown in Fig.~\ref{fig1}(b), and construct a minimal low-energy effective model.
We consider the limit of infinite on-site Coulomb interaction ($U\rightarrow\infty$) 
on both A and B sublattices, where the local Hilbert space is restricted to the empty state and singly occupied states of both spin components.
Motivated by these considerations, we construct the following minimal low-energy effective model:
\begin{eqnarray}
	H=H_0+H^{\prime},
\label{eq:ham}
\end{eqnarray}
where
\begin{eqnarray}
	H_0&=&-t\sum_{i\sigma}\left(c^{\dagger}_{i+\hat{x}A\sigma}c_{iA\sigma}+c^{\dagger}_{i+\hat{y}B\sigma}c_{iB\sigma}+{h.c.}\right)\nonumber\\
	&&-\mu\sum_{i} n_i 
    \label{eq:ham0}
    \\
	H^{\prime}&=&J\sum_{\langle ij\rangle}\left(\bm{S}_{iA}\cdot \bm{S}_{jB}-\frac{1}{4}n_{iA}n_{jB}\right)+V\sum_{\langle ij\rangle}n_{iA}n_{jB}, \nonumber \\
    \label{eq:ham_int}
\end{eqnarray}
Here, $c_{i,A,\sigma}^{\dagger}$ is the electron creation operator at site $i$ on sublattice A with spin component $\sigma$. 
$n_i=\sum_\alpha n_{i,\alpha}$ with
$\alpha=A, B$, denoting the total electron number in each unit cell, where 
$n_{i,\alpha}=\sum_{\sigma}c^{\dagger}_{i,\alpha,\sigma}c_{i,\alpha,\sigma}$.
The spin operators are defined as
$\bm{S}_{i,\alpha}=\frac{1}{2}\sum_{\sigma\sigma'}
c^{\dagger}_{i,\alpha,\sigma}\bm{\tau}_{\sigma\sigma'}
c_{i,\alpha,\sigma'}$,
respectively, where $\bm{\tau}$ denotes the Pauli matrices. 
The hopping amplitude is set as $t=1$, 
which determines the energy scale of the quasi-one-dimensional dispersion, and
$\mu$ is the chemical potential, as illustrated in Fig.~\ref{fig1}(a). 
The parameters $J$ and $V$ describe the strengths of the inter-sublattice superexchange antiferromagnetic (AF) and Coulomb interactions, respectively.

The Hamiltonian of Eq. (\ref{eq:ham}) is free of the quantum Monte Carlo (QMC) sign problem.
We consider the many-body states of fermions in the coordinate representation.
The fermions are ordered according to their spatial sequence along one row by another followed by one column by another. 
The quasi-one-dimensional hopping structure on different sublattices in the limit of 
$U\to +\infty$ does not change their sequence, and hence does not bring negative signs. 
Under the transformation $c_{iB\uparrow}\rightarrow -c_{iB\uparrow}$, 
the sign of the spin-flip term changes to negative, which does not cause sign problem either. 
Hence, the sign problem is eliminated, allowing this model to be efficiently simulated using the SSE QMC method.

To characterize the properties of itinerant altermagnetism, we first investigate spin correlations and compressibility to analyze the magnetic and charge properties of the system.
 \begin{figure}[t]
 	\begin{center}
 		\includegraphics[width=8cm]{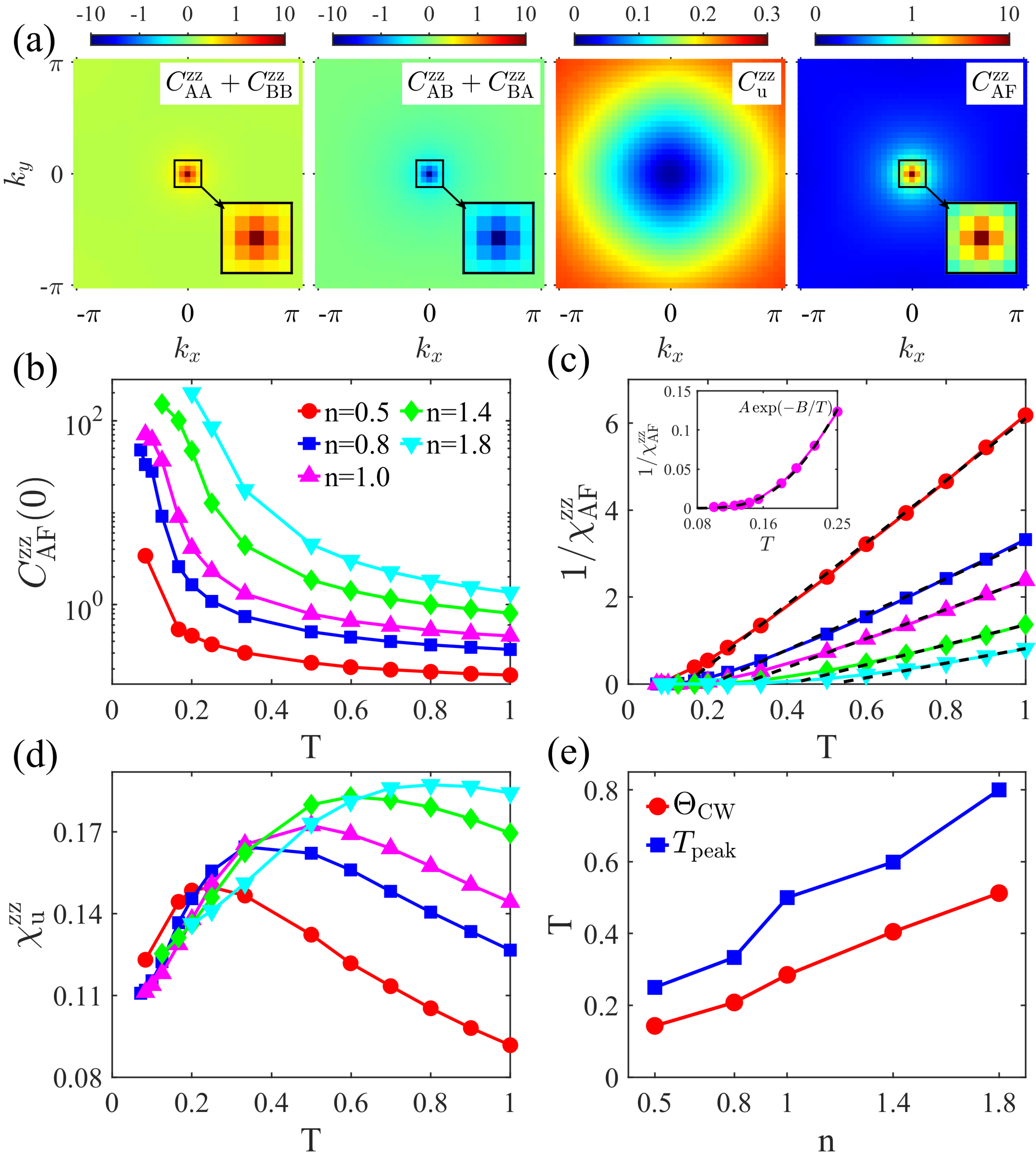}
 	\end{center} 
 	\caption{ \textbf{Spin correlations with SU(2) symmetry.}
 		\textbf{a} Momentum dependence of the spin correlations for the same and different sublattices,
 		$C_{AA}^{zz}+C_{BB}^{zz}$ and $C_{AB}^{zz}+C_{BA}^{zz}$,
 		as well as the uniform and antiferromagnetic spin correlations
 		$C_{u}^{zz}$ and $C_{AF}^{zz}$ at $L=40$.
        The results in $\textbf{b}\sim \textbf{d}$ are obtained via 
        finite-size scaling in the thermodynamic limit. 
 		\textbf{b} Temperature dependence of the antiferromagnetic spin
 		correlation at zero momentum, $C_{AF}^{zz}(\bm{0})$, for different
 		electron densities $n$.
 		\textbf{c} Temperature dependence of the inverse antiferromagnetic
 		spin susceptibility, $1/\chi_{\rm AF}^{zz}$. The inset shows the
 		exponential temperature dependence of $\chi_{\rm AF}^{zz}$ in the
 		low-temperature critical regime.
 		\textbf{d} Temperature dependence of the uniform spin susceptibility
 		$\chi_{\rm u}^{zz}$.
 		\textbf{e} Electron-density dependence of the extracted
 		Curie--Weiss temperature $\Theta_{\rm CW}$ from panel \textbf{c} and the
 		peak position $T_{\rm peak}$ of $\chi_{\rm u}^{zz}$. The parameters are $J=1$, and $V=0$.
 	}
 	\label{fig2}
 \end{figure}  

\vspace{10pt}
\noindent
\textbf{Spin correlations}\\
The equal-time orbital-dependent spin correlation function is defined as
\begin{eqnarray}
	C_{\alpha\beta}^{zz}(i,j)=\langle S^z_{i\alpha}S^z_{j\beta}\rangle,
\end{eqnarray}
with the corresponding momentum-space correlation function given by
\begin{eqnarray}
	C_{\alpha\beta}^{zz}(\bm{q})=
	\frac{1}{L^2}\sum_{ij}e^{-i\bm{q}\cdot(\bm{r}_{j\beta}-\bm{r}_{i\alpha})}
	C_{\alpha\beta}^{zz}(i,j).
\end{eqnarray}
Here, $\bm{r}_{i\alpha}$ denotes the position of sublattice $\alpha$, and 
$L^2$ represents the number of unit cells. Each unit cell contains two atoms, A and B, located at $(0,0)$ and $(1/2,-1/2)$, respectively. The uniform spin correlation and antiferromagnetic correlation are defined as $C_{\rm u}^{zz}(\bm{q})= \sum_{\alpha\beta} C^{zz}_{\alpha\beta}(\bm{q})$, and $C_{\rm AF}^{zz}(\bm{q})= \sum_{\alpha\beta}(-)^{\alpha+\beta} C^{zz}_{\alpha\beta}(\bm{q})$, where $\alpha$ represents A and B sublattices, and
$(-)^{\alpha+\beta}=\pm 1$ when $\alpha,\beta$ belong to the same or opposite sublattices, respectively.

Now we present the simulation results of 
spin correlations. 
The results in Fig.~\ref{fig2}(a) are under the parameter values of the AF exchange $J=1$ and filling $n=1$.
The quantity
$C_{AA}^{zz}(\bm{q})+C_{BB}^{zz}(\bm{q})$
exhibits a pronounced positive peak at $(0,0)$, indicating strong ferromagnetic correlations within the same sublattice. Similarly,
$C_{AB}^{zz}(\bm{q})+C_{BA}^{zz}(\bm{q})$ also shows a negative peak at $(0,0)$, suggesting antiferromagnetic correlations between different sublattices. These correlations result in  a relatively small magnitude of $C_{\rm u}^{zz}(\bm{q})$ and
a pronounced peak in $C_{\rm AF}^{zz}(\bm{q})$, consistent with the characteristic spin structure of altermagnetism. 


As lowering the temperature, the antiferromagnetic correlations grow rapidly for a wide range of electron densities $n$. We further investigate the spin susceptibility, defined as
\begin{eqnarray}
\chi_{\alpha\beta}^{zz}=\int_{0}^{\beta}d\tau\,\frac{1}{L^2}\sum_{ij}
	\left\langle \delta S^z_{i\alpha}(\tau) \delta S^z_{j\beta}\right\rangle,
\end{eqnarray}
where $\delta S_{i\alpha}^z=S_{i\alpha}^{z}-\langle S_{i\alpha}^{z}\rangle$ denotes the fluctuation of the local spin. 
The antiferromagnetic spin susceptibility,  $\chi_{\rm AF}^{zz}=
\sum_{\alpha\beta} (-)^{\alpha+\beta}
\chi^{zz}_{\alpha\beta}$,
exhibits a similar temperature dependence to $C_{\rm AF}^{zz}(0)$. 
Moreover, its inverse exhibits a linear temperature dependence in the high-temperature regime, as fitted by 
the Curie--Weiss form
$1/\chi_{\rm AF}^{zz}=(T-\Theta_{\rm CW})/C$,
as shown in Fig.~\ref{fig2}(c). 
Here, $C\propto nS(S+1)/3$, where $S$ denotes the spin magnitude.
The Curie constant $C$ characterizes the fluctuations of the
effective staggered magnetic moments.
In contrast, at low temperatures, the susceptibility follows an exponential enhancement, i.e.,
$\chi_{\rm AF}^{zz}\propto e^{B/T}$. Due to the Mermin--Wagner theorem, continuous $SU(2)$ spin symmetry cannot be spontaneously broken at finite temperature in two dimensions. 
Therefore, the long-range altermagnetic order can only emerge at zero temperature, resulting in the exponential enhancement of spin correlations approaching the quantum critical regime.

For the uniform spin susceptibility, since the total spin is conserved, it is calculated as
\begin{eqnarray}
	\chi^{zz}_{\rm u}=\frac{\beta}{L^2}\sum_{\alpha\beta}\sum_{ij}
	\left(\langle S^{z}_{i\alpha}S^{z}_{j\beta}\rangle
	-\langle S^z_{i\alpha}\rangle
	\langle S^z_{j\beta}\rangle\right).
\end{eqnarray}
Figure~\ref{fig2}(d) shows the temperature dependence of $\chi^{zz}_{\rm u}$ for different electron densities $n$, exhibiting a broad maximum in $\chi^{zz}_{\rm u}$ at $T_{\rm peak}$. 
At high temperatures, $\chi^{zz}_{\rm u}$ is small
due to thermal fluctuation.
As the temperature is lowered, spin correlations gradually develop, leading to an enhancement of $\chi^{zz}_{\rm u}$. 
At low temperatures, the emergence of antiferromagnetic correlations suppresses the uniform spin response, resulting in a decrease of $\chi^{zz}_{\rm u}$. 

Both $\Theta_{\rm CW}$ and $T_{\rm peak}$ increase with increasing electron density $n$.  
This is because antiferromagnetic correlations between the two sublattices requires sufficient occupation of both A and B sublattices. 
Higher electron density favors the development of magnetic correlations. Furthermore, both 
$\Theta_{\rm CW}$ and $T_{\rm peak}$ are enhanced by increasing $J$ (see Supplemental Material).

\begin{figure}[t]
	\begin{center}
		\includegraphics[width=8cm]{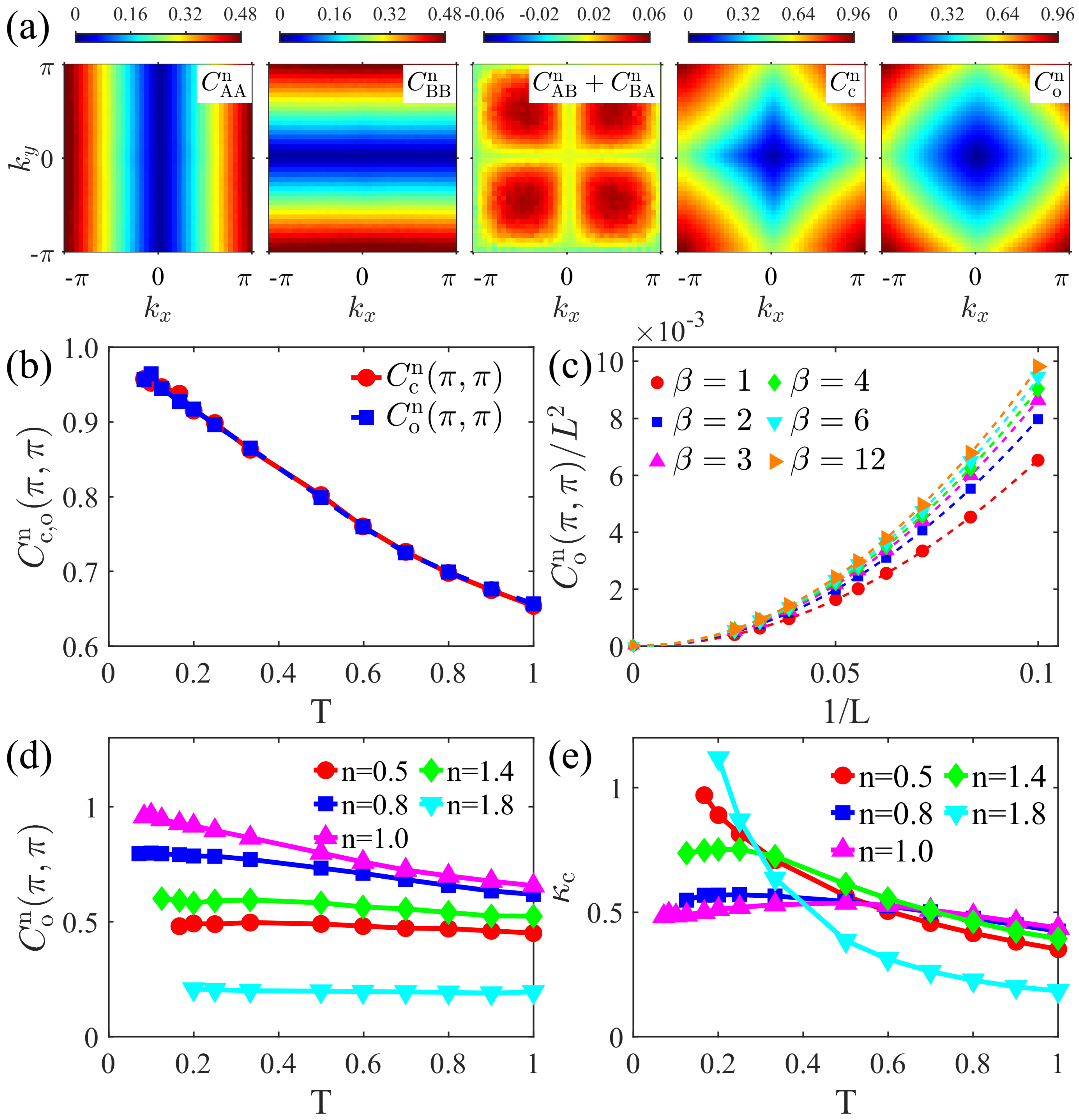}
	\end{center} 
	\caption{ \textbf{Density correlations.}
		\textbf{a} Momentum dependence of the density correlations within the same and different sublattices, $C_{AA}^{n}$, $C_{BB}^{n}$, $C_{AB}^{n}$, and $C_{BA}^{n}$, together with their charge and orbital combinations,
		$C_{c}^{n}$ and $C_{o}^{n}$ at $L=40$.
		\textbf{b} Temperature dependence of the charge and orbital correlations for $n=1$.
		\textbf{c} Finite-size scaling of the orbital structure factor $C_{o}^{n}(\pi,\pi)/L^{2}$ at different temperatures $T=1/\beta$ for $n=1$.
		\textbf{d} Temperature dependence of the orbital correlation
		$C_{o}^{n}(\pi,\pi)$ for different electron densities $n$.
		\textbf{e} Temperature dependence of the compressibility
		$\kappa_{c}$ for different $n$. Parameter values are $J=1$ and $V=0$.
	}
	\label{fig3}
\end{figure}  

\vspace{10pt}
\noindent
\textbf{Density correlations}\\
In addition to spin correlations, charge fluctuations can be characterized by the density correlation function,
\begin{eqnarray}
	C^n_{\alpha\beta}(i,j)=
	\langle n_{i\alpha}n_{j\beta}\rangle
	-\langle n_{i\alpha}\rangle\langle n_{j\beta}\rangle,
\end{eqnarray}
with its Fourier transformation given by
\begin{eqnarray}
	C_{\alpha\beta}^{n}(\bm{q})=
	\frac{1}{L^2}\sum_{ij}
	e^{-i\bm{q}\cdot(\bm{r}_{j\beta}-\bm{r}_{i\alpha})}
	C_{\alpha\beta}^{n}(i,j).
\end{eqnarray}
The charge and orbital correlations are then defined as $C_{c}^{n}(\bm{q})=
\sum_{\alpha\beta} C^{n}_{\alpha\beta}$
and 
$C_{c}^{o}(\bm{q})=
\sum_{\alpha\beta} (-)^{\alpha+\beta} C^{n}_{\alpha\beta}(\bm{q})$.

As shown in Fig.~\ref{fig3}(a), the density correlations within the A (B) sublattice exhibit oscillatory behavior along the $x$ ($y$) direction, resulting in pronounced peaks at $(\pi,\pi)$ in both the charge and orbital correlation functions, $C_c^n$ and $C_o^n$. Since the inter-sublattice density correlations $C_{AB}^{n}$ nearly vanish at $(\pi,\pi)$, the charge and orbital correlations become almost identical, as shown in Fig.~\ref{fig3}(b). Although both quantities increase as the temperature is lowered, their corresponding order parameters vanish in the thermodynamic limit, as demonstrated in Fig.~\ref{fig3}(c). Therefore, the charge and orbital orders remain short-ranged. The weak temperature dependence of $C_o^n$ for different electron densities $n$ in Fig.~\ref{fig3}(d) further supports the absence of long-range orbital order.

The compressibility can be further analyzed as
$\kappa_{c}=\sum_{\alpha\beta} \kappa_{\alpha\beta}$, 
where
\begin{eqnarray}
	\kappa_{\alpha\beta}=
	\frac{\beta}{L^2}\sum_{ij}C_{\alpha\beta}^{n}(i,j).
\end{eqnarray}
As shown in Fig.~\ref{fig3}(e), $\kappa_{c}$ remains
finite over the entire temperature range, consistent with the existence of a compressible metallic state. At high temperatures, the charge degrees of freedom are incoherent, resulting in the atomic-limit behavior
$T\kappa_c\sim n(1-n/2)$.
As the temperature is lowered, the charge compressibility gradually increases and eventually saturates. Together with the Curie--Weiss behavior observed in the antiferromagnetic spin susceptibility $\chi_{\rm AF}^{zz}$, these results suggest the possible realization of a Curie--Weiss metal \cite{Foo2004,Merino2006,Svanidze2015,Xu2015,Xia2026Nature}, a characteristic feature associated with itinerant magnetism.

\begin{figure}[t]
	\begin{center}
		\includegraphics[width=8cm]{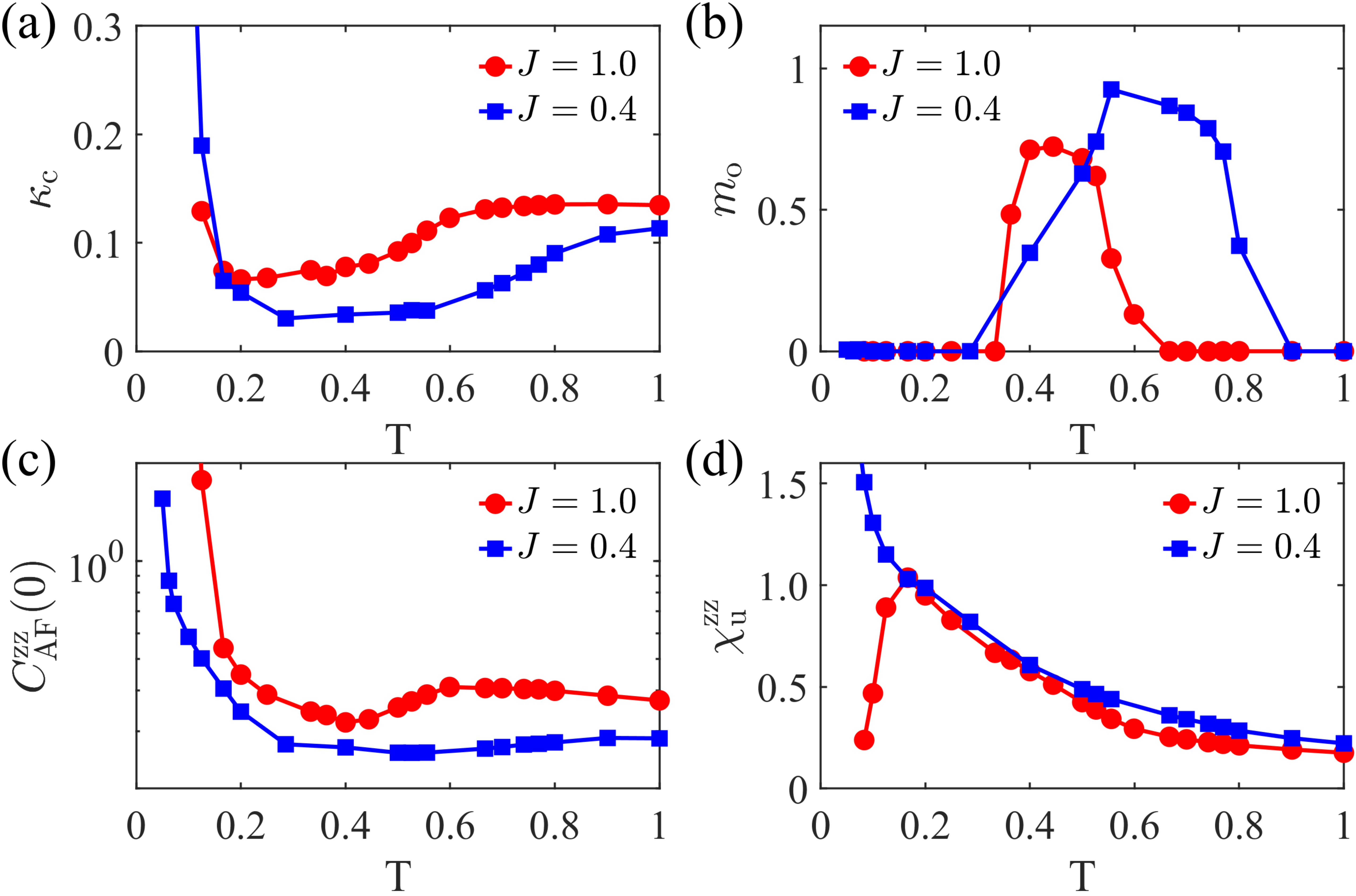}
	\end{center} 
	\caption{ \textbf{Orbital order and possible metal--insulator transition
			induced by strong Coulomb interaction $V=2$.}
		 Temperature dependence of \textbf{a} the compressibility
		$\kappa_c$, \textbf{b} the orbital order parameter
		$m_o$, \textbf{c} the antiferromagnetic spin
		correlation $C_{\rm AF}^{zz}(\bm{0})$ and \textbf{d} the uniform spin susceptibility
		$\chi_{\rm u}^{zz}$
		for $J=1$ and $J=0.4$ at $n=1$.
	}
	\label{fig4}
\end{figure}  

\vspace{10pt}
\noindent
\textbf{Orbital order}\\
At $V=0$, the system exhibits a possible compressible metallic state, raising the question of whether a sufficiently strong inter-sublattice Coulomb interaction $V$ can drive a metal--insulator transition.
Indeed, we find that increasing $V$ substantially suppresses the compressibility $\kappa_c$, reducing it from approximately
$0.5$ to below $0.1$ at $n=1.0$.

At $V=2$, the charge compressibility is further suppressed at
intermediate temperatures, as shown in Fig.~\ref{fig4}(a), suggesting
a possible tendency toward an insulating state.
Meanwhile, the dominant peak of the orbital correlation
$C_o^n(\bm{q})$ shifts from $(\pi,\pi)$ to zero momentum.
To characterize the orbital order, we define the orbital order parameter as $	m_o=\lim_{L\rightarrow\infty}
\sqrt{C_o^n(\bm{0})/L^2}$.
As shown in Fig.~\ref{fig4}(b), $m_o$ exhibits a dome-shaped
temperature dependence, indicating a re-entrant orbital-ordered
phase. Specifically, $m_o$ vanishes at high temperatures, becomes
finite upon cooling, and eventually vanishes again upon further
cooling. Notably, the temperature range of orbital order
at $J=0.4$ is substantially broader than that at $J=1.0$,
suggesting a competition between orbital order and
altermagnetic correlations.

In particular, orbital order is favored at intermediate
temperatures, whereas the enhancement of altermagnetic
correlations upon further cooling suppresses the orbital order.
This competition is also reflected in the suppression of
the antiferromagnetic correlation $C_{\rm AF}^{zz}$
at intermediate temperatures, as shown in Fig.~\ref{fig4}(c).
Additionally, the development of orbital order shifts the peak
of the uniform spin susceptibility $\chi_{\rm u}^{zz}$ toward
lower temperatures,
as illustrated in Fig.~\ref{fig4}(d).

\begin{figure}[t]
	\begin{center}
		\includegraphics[width=8cm]{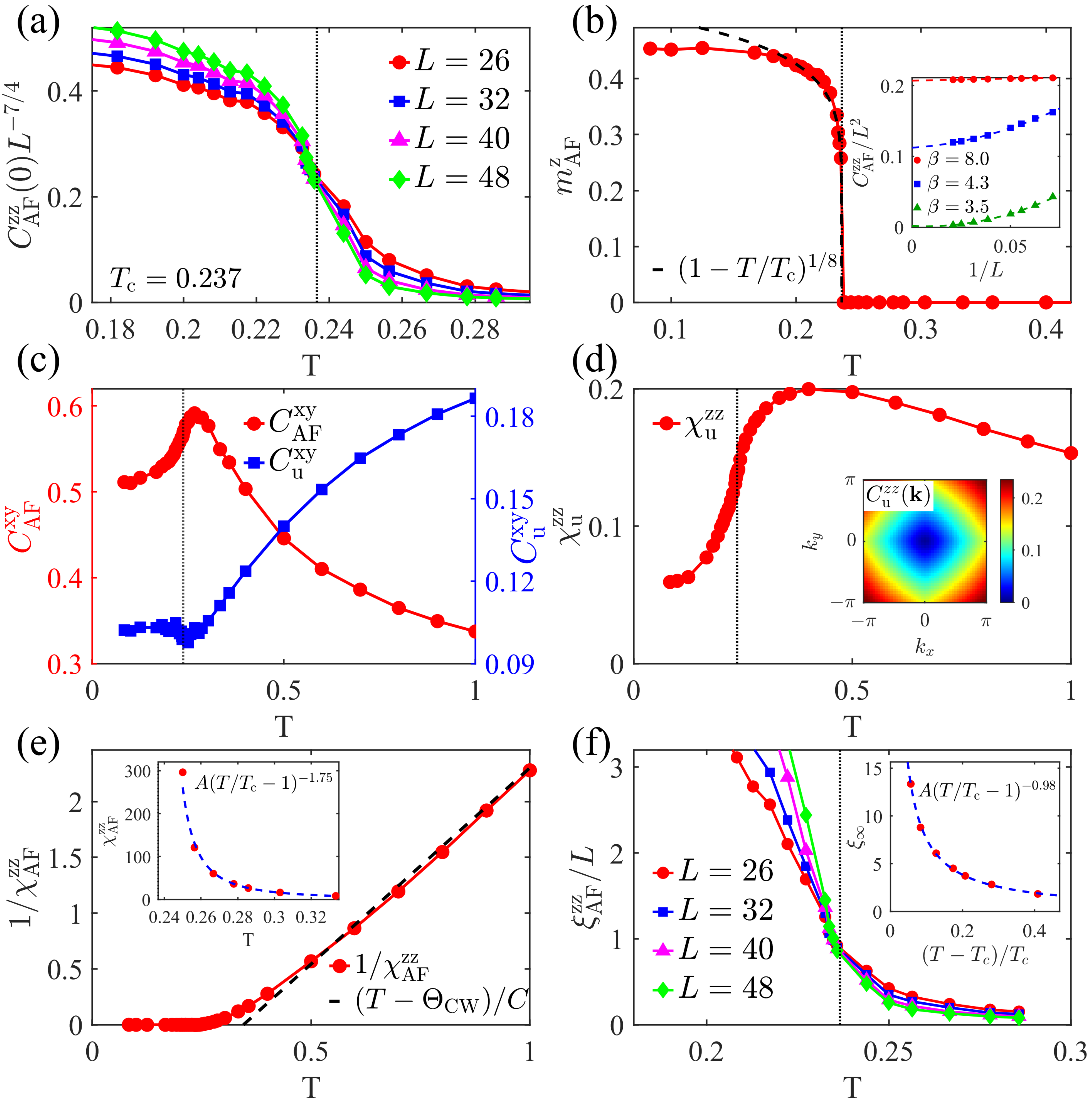}
	\end{center} 
	\caption{ \textbf{Two-dimensional Ising transition induced by anisotropic
			antiferromagnetic interaction.}
		\textbf{a} Temperature(T) dependence of
		$C_{\rm AF}^{zz}(\bm{0})L^{-7/4}$, where the critical temperature is extracted as
		$T_c=0.2366$.
		\textbf{b} T-dependence of the altermagnetic order
		parameter. The inset shows the finite-size scaling of the
		corresponding structure factor $C_{\rm AF}^{zz}(\bm{0})/L^2$.
		\textbf{c} T-dependence of the transverse spin
		correlations $C_{\rm AF}^{xy}$ and $C_{\rm u}^{xy}$.
		\textbf{d} T-dependence of the uniform spin susceptibility
		$\chi_{\rm u}^{zz}$. The inset shows the momentum dependence of the
		uniform longitudinal spin correlation $C_{\rm u}^{zz}(\bm{k})$.
		\textbf{e} T-dependence of the inverse same-sublattice
		spin susceptibility $1/\chi_{\rm AF}^{zz}$ with Curie--Weiss fitting
		in the high-temperature regime. The inset shows the critical
		behavior of $\chi_{\rm AF}^{zz}$ above $T_c$.
		\textbf{f} T-dependence of the extracted correlation
		length $\xi_{\rm AF}^{zz}/L$. The inset shows the critical
		scaling behavior of the correlation length in the thermodynamic
		limit. The data are obtained at $J_{xy}=0.5$,~$J_z=1$,~$V=0$ and $n=1$.
	}
	\label{fig5}
\end{figure}  

\vspace{10pt}
\noindent
\textbf{Anisotropic antiferromagnetic interaction}\\
To investigate the altermagnetic phase transition at finite temperature,
we introduce an anisotropic XXZ superexchange interaction as $\sum_{\langle ij\rangle}\left(J_{xy}(S_{iA}^xS_{jB}^x+S_{iA}^yS_{jB}^y)+J_{z}(S_{iA}^zS_{jB}^z- \frac{1}{4}n_{iA}n_{jB})\right)$,
where $J_z>J_{xy}$.

Since the easy-axis anisotropy explicitly breaks the SU(2)
spin rotational symmetry, a finite-temperature phase transition
associated with altermagnetic order becomes possible.
Figure~\ref{fig5}(a) shows the temperature dependence of
$C_{\rm AF}^{zz}(\bm{0})L^{-7/4}$ for different system sizes
at $J_{xy}=0.5$, $J_z=1.0$, $V=0$, and $n=1.0$.
The curves intersect at a critical temperature
$T_c=0.237(1)$, consistent with the finite-size scaling
behavior of the two-dimensional (2D) Ising universality class.
The antiferromagnetic order parameter is defined as
$m_{\rm AF}^{z}=
\lim_{L\rightarrow\infty}
\sqrt{C_{\rm AF}^{zz}(\bm{0})/L^2}$.
As shown in Fig.~\ref{fig5}(b), the order parameter exhibits a
continuous phase transition and follows the critical
scaling form
$m_{\rm AF}^{z}=A(1-T/T_c)^{1/8}$
below $T_c$, further supporting the 2D Ising universality class.

The transverse spin correlations exhibit a distinct
temperature dependence.
As shown in Fig.~\ref{fig5}(c), the transverse antiferromagnetic
correlation $C_{\rm AF}^{xy}$ develops a maximum above $T_c$, whereas
the transverse uniform spin correlation $C_{\rm u}^{xy}$
exhibits a dip near the transition.
Meanwhile, the longitudinal uniform spin correlation
$C_{\rm u}^{zz}(\bm{q})$ develops a pronounced peak at
$(\pi,\pi)$ at low temperatures, while the uniform
spin susceptibility $\chi_{\rm u}^{zz}$ retains a broad
maximum around $T_{\rm peak}=0.40$, as shown in Fig.~\ref{fig5}(d).
Upon cooling, the development of longitudinal magnetic
correlations suppresses the transverse spin fluctuations.
Once long-range altermagnetic order is established
below $T_c$, the transverse uniform spin correlation
$C_{\rm u}^{xy}$ becomes nearly temperature independent.

Furthermore, the antiferromagnetic spin susceptibility
$\chi_{\rm AF}^{zz}$ obeys the Curie--Weiss law at elevated temperatures, yielding a characteristic temperature $\Theta_{\rm CW}=0.345(7)$.
Upon approaching $T_c$ from above, the susceptibility
exhibits a critical enhancement fitted by
$\chi_{\rm AF}^{zz}=A(T/T_c-1)^{-\gamma}$ 
with $\gamma=1.75(5)$, in close agreement with the
2D Ising critical exponent $\gamma=7/4$.

To characterize the critical behavior, we
also calculate the antiferromagnetic correlation length $\xi_{\rm AF}$
using the second-moment estimator $\xi_{\rm AF}=
\frac{1}{2\sin(\pi/L)}
\sqrt{
	\frac{C_{\rm AF}^{zz}(\bm{0})}
	{C_{\rm AF}^{zz}(\bm{q}_{\rm min})}-1}$
,
where $\bm{q}_{\rm min}=(0,2\pi/L)$ or $(2\pi/L,0)$
is the smallest nonzero momentum.
As shown in Fig.~\ref{fig5}(f), the crossing of
$\xi_{\rm AF}/L$ for different system sizes
provides an independent estimate of the critical
temperature, consistent with $T_c=0.237$.
Above $T_c$, the correlation length in the
thermodynamic limit follows the scaling form $	\xi_{\infty}=A(T/T_c-1)^{-\nu}$,
with the fitted exponent $\nu=0.98(2)$, in excellent
agreement with the 2D Ising value $\nu=1$.
Together, these results establish that the
finite-temperature altermagnetic transition belongs
to the 2D Ising universality class.

\begin{figure}[t]
	\begin{center}
		\includegraphics[width=8cm]{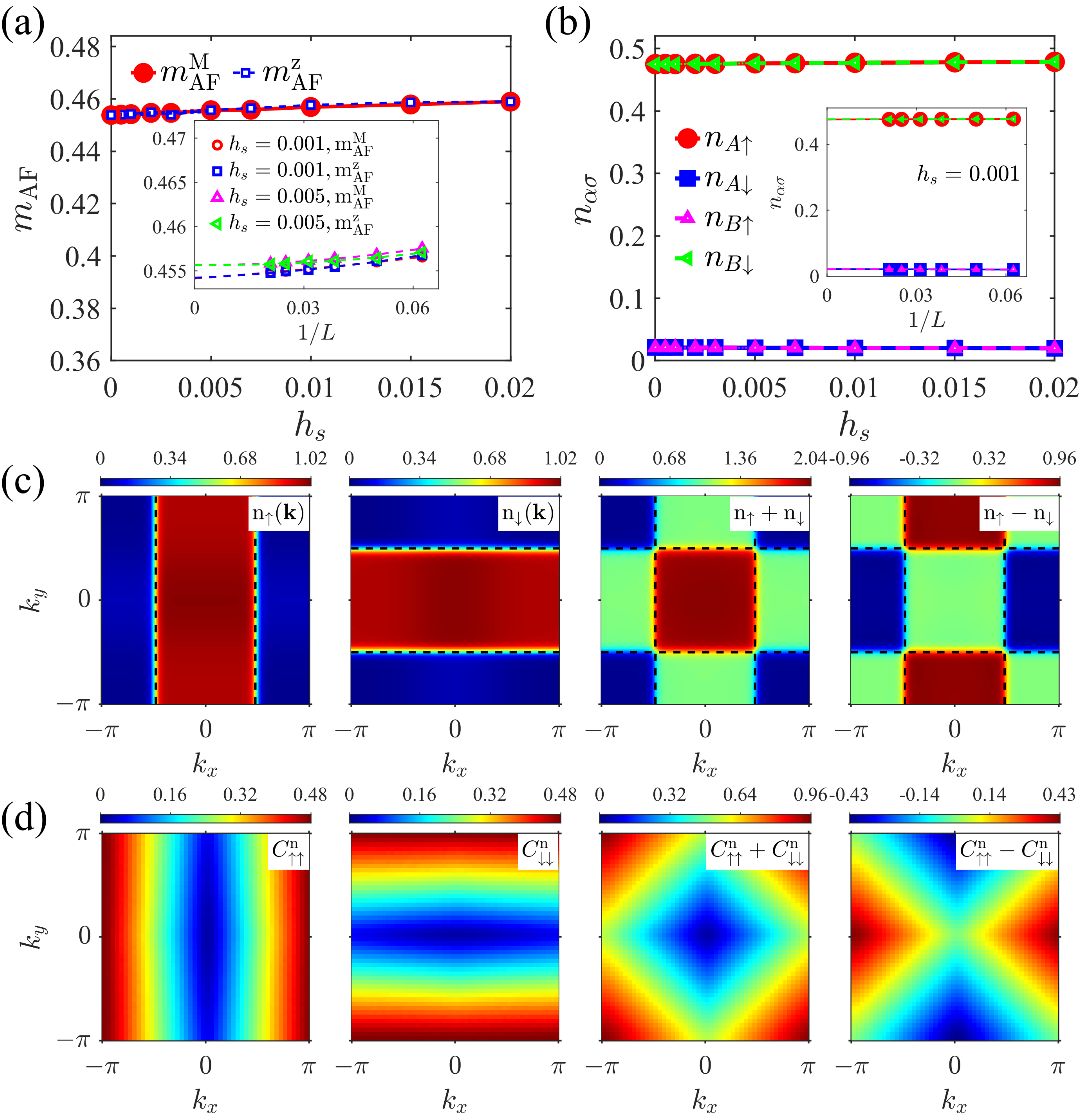}
	\end{center} 
	\caption{ \textbf{Spontaneous symmetry breaking under anisotropic
			antiferromagnetic interaction.}
		\textbf{a} Two definitions of the altermagnetic order parameter,
		$m_{\rm AF}^{M}$ and $m_{\rm AF}^{z}$, as functions of the staggered
		magnetic field $h_s$.
		\textbf{b} Spin- and sublattice-resolved electron densities
		$n_{\alpha,\sigma}$ with $\alpha=A,B$ and
		$\sigma=\uparrow,\downarrow$ under the staggered magnetic field
		$h_s$.
		\textbf{c} Momentum distribution of the spin-dependent electron
		density $n_{\sigma}(\bm{k})$, together with its sum and difference
		between two spin channels  at $h_s\rightarrow0$ for $L=48$.
		\textbf{d} Momentum dependence of the spin-dependent charge
		correlations $C_{\uparrow\uparrow}^{n}$ and $C_{\downarrow\downarrow}^{n}$,
		as well as their sum and difference at $h_s\rightarrow0$ for
        $L=48$. 
		The parameters are $J_{xy}=0.5$, $J_z=1.0$, $V=0$, $n=1$, and
		$T=0.1$.
	}
	\label{fig6}
\end{figure}  

To further investigate the spontaneous symmetry breaking
associated with altermagnetic order, we introduce a small
staggered magnetic field $h_s$ through
$H_h=-h_s\sum_{i\alpha}(-1)^{p(\alpha)}S_{i\alpha}^z$,
where $p(\alpha)=0,1$ for $\alpha=A,B$, respectively.
In addition to the antiferromagnetic order parameter
$m_{\rm AF}^z$ extracted from the spin correlation function,
we directly evaluate the staggered magnetization in the
thermodynamic limit $m_{\rm AF}^{M}=
\lim_{h_s\rightarrow 0^+}
\lim_{L\rightarrow\infty}
\frac{1}{L^2}\sum_i
\left\langle S_{iA}^z-S_{iB}^z\right\rangle$.
As shown in Fig.~\ref{fig6}(a), both order parameters remain finite
in the thermodynamic limit as $h_s\rightarrow 0^+$,
providing further evidence for spontaneous altermagnetic
symmetry breaking.

To characterize the nature of this phase, we analyze the
spin-dependent electron density on different sublattices in the
zero-$h_s$ limit. The spin-resolved density is defined as $	n_{\alpha\sigma}=
\frac{1}{L^2}\sum_i
\langle c_{i\alpha\sigma}^{\dagger}c_{i\alpha\sigma}\rangle$ .
As shown in Fig.~\ref{fig6}(b), $n_{A\uparrow}$ and $n_{B\downarrow}$
are significantly larger than $n_{A\downarrow}$ and $n_{B\uparrow}$,
indicating strong spin--sublattice locking. Specifically, the
$d_{xz}$-dominated A sublattice is predominantly occupied by
spin-up electrons, whereas the $d_{yz}$-dominated B sublattice mainly hosts spin-down electrons.

This spin-orbital-sublattice locking naturally gives rise to
altermagnetic symmetry, under which the spin-up $d_{xz}$ orbital
is mapped onto the spin-down $d_{yz}$ orbital by the combined
symmetry operation $C_{4z}\mathcal{T}$. In the absence of
spin--orbit coupling, the time-reversal operation $\mathcal{T}$
can be replaced by a $\pi$ spin rotation about either the $x$
or $y$ axis. 
Moreover, the spin polarization and quasi-one-dimensional
dispersions of the $d_{xz}$ and $d_{yz}$ orbitals give rise to
spin-dependent quasi-one-dimensional Fermi surfaces, as shown
in Fig.~\ref{fig6}(c), reflecting the characteristic
spin--momentum locking of the altermagnetic state.
The spin-up Fermi surface mainly extends along the
$y$ direction, whereas the spin-down Fermi surface extends along
the $x$ direction. These two components together
form the complete spin-dependent Fermi surface, while their difference,
$n_{\uparrow}-n_{\downarrow}$, directly reflects the
altermagnetic symmetry.

By further analyzing the spin-dependent density correlations in Fig.~\ref{fig6}(d),
we identify a spin-dependent short-range charge modulation in
the altermagnetic phase. Although the spin-resolved charge
correlations exhibit a quasi-one-dimensional structure, the total
charge correlation develops pronounced peaks at $(\pi,\pi)$,
similar to the behavior observed in the spin correlations.
Therefore, the spin-dependent charge modulation gives rise to
a short-range spin-density-wave-like feature associated with the
altermagnetic state. Moreover, the difference between the two
spin channels, $C_{\uparrow\uparrow}^{n}-C_{\downarrow\downarrow}^{n}$,
also reflects the characteristic symmetry of altermagnetism.

\vspace{10pt}
\noindent
\textbf{Conclusion and Discussion}\\
In conclusion, we propose a microscopic mechanism for the
emergence of altermagnetic metallic states in AV$_2$Se$_2$O-related systems.
Sign-problem-free SSE quantum Monte Carlo simulations are performed to analyze spin and charge correlations. 
We demonstrate that the inter-sublattice antiferromagnetic superexchange interaction can stabilize an altermagnetic phase, 
accompanied by
the Curie--Weiss magnetic behavior and finite compressibility,
which are characteristic features of itinerant magnetism.
Furthermore, the inter-sublattice Coulomb interaction induces
orbital order at intermediate temperatures and may drive a
metal--insulator transition.
By introducing the Ising-type magnetic anisotropy, we explore the spontaneous symmetry breaking associated with the
altermagnetic state. 
In this regime, various characteristic altermagnetism properties can be directly identified, including
the spin-dependent sublattice polarization, symmetry-related spin-dependent Fermi surfaces, and short-range spin-dependent
charge correlations.

 \vspace{20pt}
 \noindent    
 \textbf{Data availability}
 \noindent The data that support the findings of this study are available from the corresponding author upon reasonable request.
 
 \vspace{20pt}
 \noindent  
 \textbf{Code availability}
 \noindent The code used in this study is available from the corresponding author upon reasonable request.

 \vspace{20pt}
 \noindent 
 

\makeatletter
\let\oldaddcontentsline\addcontentsline
\renewcommand{\addcontentsline}[3]{}
\makeatother
\bibliographystyle{nature-communications-fixed}
\bibliography{refs}
\makeatletter
\let\addcontentsline\oldaddcontentsline
\makeatother

\vspace{20pt}

\noindent        
\textbf{Acknowledgements}

 The authors are grateful to Shenglong Xu, Junwei Liu, and Huanghui Chen for the helpful discussions.
They are supported by National Natural Science Foundation of China (No. 12574274) and the New Cornerstone Science Foundation. They also acknowledge the computation resource provided by Westlake HPC Center.

\vspace{20pt}
\noindent
\textbf{Author contributions}

\noindent C. W. conceived the idea and supervised the project;  Q. Q. performed the calculations; C. W. and Q. Q. wrote the paper.

\vspace{20pt}
\noindent
\textbf{Competing interests}

\noindent The authors declare no competing interests.

\vspace{20pt}
\noindent
\textbf{Additional information}

\noindent \textbf{Correspondence} and requests for materials should be addressed to C. Wu.

\onecolumngrid

\newpage
\onecolumngrid
\begin{appendix}
	\newpage
	\begin{center} {\large \textbf{Microscopic mechanism for itinerant
				altermagnetism\\
				Supplemental Material}}
	\end{center}
\tableofcontents
	\renewcommand{\thefigure}{S\arabic{figure}}
	\renewcommand{\theequation}{S\arabic{equation}}
	\setcounter{equation}{0}
	\setcounter{figure}{0}
	
	\setcounter{table}{0}

\section{I. Microscopic considerations underlying the model}
The AV$_2$Se$_2$O family features two V sublattices, labeled A and B, whose dominant orbital characters near the Fermi level are $d_{xz}$ and $d_{yz}$, respectively. In addition to these orbitals, the $d_{xy}$ orbital also plays an important role in the magnetic properties. In particular, the relatively localized $d_{xy}$ orbital can develop a strong inter-sublattice antiferromagnetic superexchange interaction $J_{AB}^{xy}$, described by $J_{AB}^{xy}\bm{S}_{A,xy}\cdot\bm{S}_{B,xy}$.
This interaction originates from virtual hopping between the $d_{xy}$ orbitals on the A and B sublattices through a $\sigma$-type bonding channel. An electron can virtually hop from one sublattice to the other and subsequently hop back, generating an effective antiferromagnetic superexchange interaction.

Furthermore, the $d_{xy}$ orbital is coupled to the $d_{xz}$ ($d_{yz}$) orbital on the same V site through the Hund's rule interaction. The corresponding interaction is given by $-J_H\left(
\bm{S}_{A,xz}\cdot\bm{S}_{A,xy}
+\bm{S}_{B,yz}\cdot\bm{S}_{B,xy}
\right)$.
Here, we take $J_{AB}^{xy}>0$ and $J_H>0$, corresponding to antiferromagnetic inter-sublattice superexchange and on-site Hund's coupling, respectively.

We first consider an isolated two-site A--B system in the strong-$J_{AB}^{xy}$ limit. The two localized $d_{xy}$ spins form a spin-singlet ground state with energy $E_s=-3J_{AB}^{xy}/4$, while the triplet states lie at an energy $E_t=J_{AB}/4$. Thus, the excitation energy from the singlet to the triplet sector is $\Delta E=J_{AB}^{xy}$. The Hund coupling can virtually excite the $d_{xy}$ spin singlet into the triplet sector through the action of $\bm{S}_{A,xy}$ and $\bm{S}_{B,xy}$. By integrating out these excited triplet states using second-order perturbation theory, we obtain an effective interaction between the itinerant electrons:
$J_H^2/(2J_{AB}^{xy})
\bm{S}_{A,xz}\cdot\bm{S}_{B,yz}$,
up to an additive constant and single-site terms. Since the effective coupling is positive, it describes an antiferromagnetic interaction between $d_{xz}$ orbital on sublattice A and $d_{yz}$ orbital on sublattice B.

Additionally, the superexchange interaction for the $d_{xy}$ orbitals also contains a density-density term, $-J_{AB}^{xy}n_{A,xy}n_{B,xy}/4$. In the actual system, the total electron density per V site is constrained to be $n_t$ for the general case without density modulation. Accordingly, the $d_{xy}$ orbital densities can be expressed as $n_{A,xy}=n_t-n_{A,xz}$ and $n_{B,xy}=n_t-n_{B,yz}$. The density interaction then becomes $-J_{AB}^{xy}
(n_t-n_{A,xz})(n_t-n_{B,yz})/4$.
After neglecting the constant and single-particle terms, we obtain an effective inter-sublattice density interaction between the $d_{xz}$ orbital on sublattice A and the $d_{yz}$ orbital on sublattice B:
$-J_{AB}^{xy}n_{A,xz}n_{B,yz}/4$.
This term energetically favors the simultaneous occupation of the two itinerant orbitals, thereby promoting inter-sublattice antiferromagnetic correlations.

Meanwhile, inter-orbital Coulomb interactions may also contribute to the effective density interaction between the two sublattices. In particular, when an electron in the $d_{xy}$ orbital virtually hops from sublattice A to sublattice B and subsequently hops back, the associated second-order virtual processes, in the presence of inter-orbital Coulomb interactions, can generate an effective density-density interaction between the $d_{xz}$ orbital on sublattice A and the $d_{yz}$ orbital on sublattice B.

In the strong-$J_{AB}^{xy}$ limit, the localized $d_{xy}$ spins on the
A and B sublattices exhibit strong local antiferromagnetic
correlations. Through the ferromagnetic Hund coupling, the spin
of the $d_{xz}$ orbital on sublattice A and that of the
$d_{yz}$ orbital on sublattice B tend to align with their
respective local $d_{xy}$ spins. Consequently, the itinerant
spins on the two sublattices inherit the local antiferromagnetic
spin correlations. Furthermore, a strong onsite Coulomb
interaction suppresses double occupancy combined with strong $J_{AB}^{xy}$, favoring single
occupancy of the $d_{xz}$ and $d_{yz}$ orbitals.

Thus, although the orbital geometry allows an electron in the $d_{xz}$ orbital on sublattice A to hop to the $p_z$ orbital of an intermediate O atom and subsequently to the $d_{yz}$ orbital on sublattice B through $\pi$-bond hybridization, the corresponding low-energy hopping process is forbidden by spin conservation because the relevant $d_{xz}$ and $d_{yz}$ states have opposite spin polarizations. Such a process can become allowed only with the spin--orbit coupling. By contrast, the intra-sublattice hopping connects states with the same spin polarization and is therefore allowed.

In addition to the O-mediated $d$-$p$-$d$ hopping process, the intra-sublattice hopping along the $x$ ($y$) direction for sublattice A (B) may also originate from either direct $dd$ hybridization between neighboring V sites with the same orbital character or an Se-mediated second-order $d$-$p$-$d$ hopping process.

By contrast, the transverse hopping along the $y$ ($x$) direction
for the A (B) sublattice is much weaker because it involves an
indirect $d$-$p$-$d$ hopping process mediated by Se $p$ orbitals
located below the V--O plane.

\section{II. SSE quantum Monte Carlo simulations of the mixed-dimensional superexchange model}

Motivated by these considerations, we employ the stochastic series expansion (SSE) quantum Monte Carlo
method to simulate the following mixed-dimensional superexchange model:
\begin{eqnarray}
	H=H_0+H^{\prime},
\end{eqnarray}
where
\begin{eqnarray}
	H_0&=&-t\sum_{i\sigma}\left(
	c^{\dagger}_{i+\hat{x},A,\sigma}c_{i,A,\sigma}
	+c^{\dagger}_{i+\hat{y},B,\sigma}c_{i,B,\sigma}
	+{\rm h.c.}\right)
	-\mu\sum_{i,\alpha=A,B}n_{i,\alpha},\nonumber\\
	H^{\prime}&=&
	J\sum_{\langle ij\rangle}
	\left(
	\bm{S}_{i,A}\cdot\bm{S}_{j,B}
	-\frac{1}{4}n_{i,A}n_{j,B}
	\right)
	+V\sum_{\langle ij\rangle}n_{i,A}n_{j,B},
\end{eqnarray}
where the density term $-\frac{J}{4}n_{i,A}n_{j,B}$ energetically favors the simultaneous occupation of the A and B sublattices, thereby promoting inter-sublattice spin correlations and enhancing the effect of antiferromagnetic exchange.

Here, the density and spin operators are defined as
\begin{eqnarray}
	n_{i,\alpha}&=&\sum_{\sigma}
	c^\dagger_{i,\alpha,\sigma}c_{i,\alpha,\sigma},~~~~
	\bm{S}_{i,\alpha}=
	\frac{1}{2}\sum_{\sigma\sigma'}
	c^\dagger_{i,\alpha,\sigma}
	\bm{\tau}_{\sigma\sigma'}
	c_{i,\alpha,\sigma'},
\end{eqnarray}
where $\bm{\tau}$ represents the Pauli matrices.

We consider the limit of infinite local Hubbard interaction,
\begin{eqnarray}
	H_U=U\sum_{i,\alpha=A,B}n_{i\alpha\uparrow}n_{i\alpha\downarrow},
\end{eqnarray}
with $U\rightarrow\infty$, where double occupancy is completely
excluded. In this case, the model is free of the sign problem in the
SSE representation. However, when finite $U$ is considered, double
occupancy becomes allowed and may introduce negative Monte Carlo
weights.

To illustrate the origin of the sign problem for finite $U$, we
consider a closed hopping-exchange loop:
\begin{eqnarray}
	|\downarrow\rangle_{A1}|\uparrow\rangle_{A2}|\downarrow\rangle_{B}
	&\xrightarrow{t}&
	|0\rangle_{A1}|\uparrow\downarrow\rangle_{A2}|\downarrow\rangle_{B}\xrightarrow{-t}
	|\uparrow\rangle_{A1}|\downarrow\rangle_{A2}|\downarrow\rangle_{B},
	\nonumber\\
	|\downarrow\rangle_{A1}|\uparrow\rangle_{A2}|\downarrow\rangle_{B}
	&\xrightarrow{J_{xy}}&
	|\downarrow\rangle_{A1}|\downarrow\rangle_{A2}|\uparrow\rangle_{B}
	\xrightarrow{J_{xy}}
	|\uparrow\rangle_{A1}|\downarrow\rangle_{A2}|\downarrow\rangle_{B}.
\end{eqnarray}
The combined process has a weight proportional to
$-t^2J_{xy}^2$, which is negative and therefore generates a
negative Monte Carlo configuration weight, leading to the sign
problem.

We also note that the chemical potential and density--density
interaction terms are diagonal in the occupation-number basis
and therefore do not give rise to a sign problem. It is thus
sufficient to examine the off-diagonal terms arising from
electron hopping and antiferromagnetic spin exchange.

For the hopping terms, we order the fermionic basis states
associated with the $d_{xz}$ ($d_{yz}$) orbitals row by row
(column by column) and impose periodic (antiperiodic) boundary
conditions on chains containing an odd (even) number of
electrons. With this convention, the sign problem associated
with electron hopping is eliminated.
For the antiferromagnetic interaction, the transformation
$c_{iB\uparrow}\rightarrow -c_{iB\uparrow}$ reverses the sign
of the spin-flip terms, changing their coefficient from
$J/2$ to $-J/2$. Consequently, the corresponding off-diagonal
matrix elements of $-H$ become nonnegative, thereby avoiding
the sign problem associated with antiferromagnetic spin exchange.

\begin{figure}[htbp]
	\begin{center}
		\includegraphics[width=14cm]{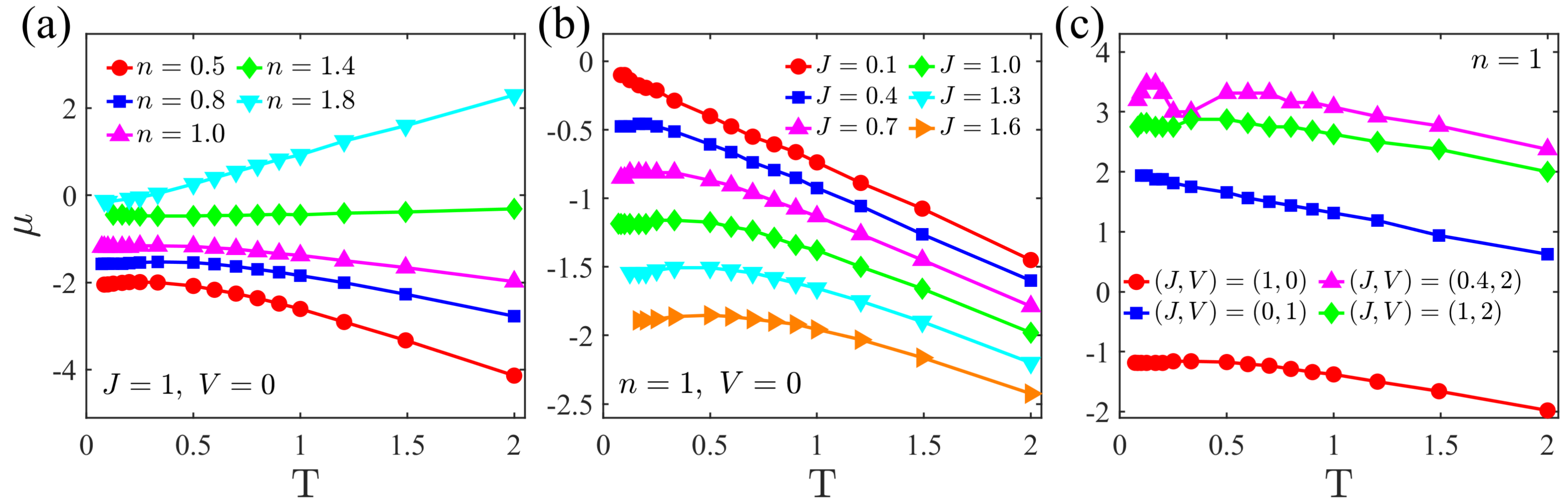}
	\end{center} 
	\caption{\textbf{Chemical potential.}
		\textbf{a} Temperature dependence of the chemical potential for
		different electron densities $n$ at $J=1$ and $V=0$.
		\textbf{b} Temperature dependence of the chemical potential for
		different superexchange interactions $J$ at $n=1$ and $V=0$.
		\textbf{c} Temperature dependence of the chemical potential for
		different combinations of $J$ and $V$ at $n=1$.
		The chemical potential is determined for $L=10$ to achieve the
		target electron density.
	}
	\label{figS1}
\end{figure}  

In the quantum Monte Carlo simulations, we perform $150000$ Monte Carlo
steps for thermalization and $100000$ steps for measurements. Each
Monte Carlo step consists of a diagonal vertex update and an
off-diagonal vertex update, where the latter is implemented using the
directed-loop algorithm. For larger system sizes, such as $L=40$ and
$L=48$, we increase the number of Monte Carlo steps to $300000$ for
thermalization and $200000$ for measurements to ensure sufficient
convergence. During the measurement stage, observables are sampled
every 10 Monte Carlo steps to reduce autocorrelation effects. We also note that, for most parameter sets, 20 independent
simulations are performed in parallel using MPI on 20 CPU cores.

To fix the electron density, we take advantage of the weak size
dependence of the density in this system. The chemical potential is
adjusted such that
$|\langle n\rangle-n_0|<0.005$
for $L=10$, where $n_0$ denotes the target electron density and
$\langle n\rangle$ is the average density obtained from the Monte
Carlo simulations. As shown in Fig.~\ref{figS1}, we present the temperature
dependence of the chemical potential for different electron
densities $n$, superexchange interactions $J$, and Coulomb interactions $V$.

\begin{figure}[htbp]
	\begin{center}
		\includegraphics[width=14cm]{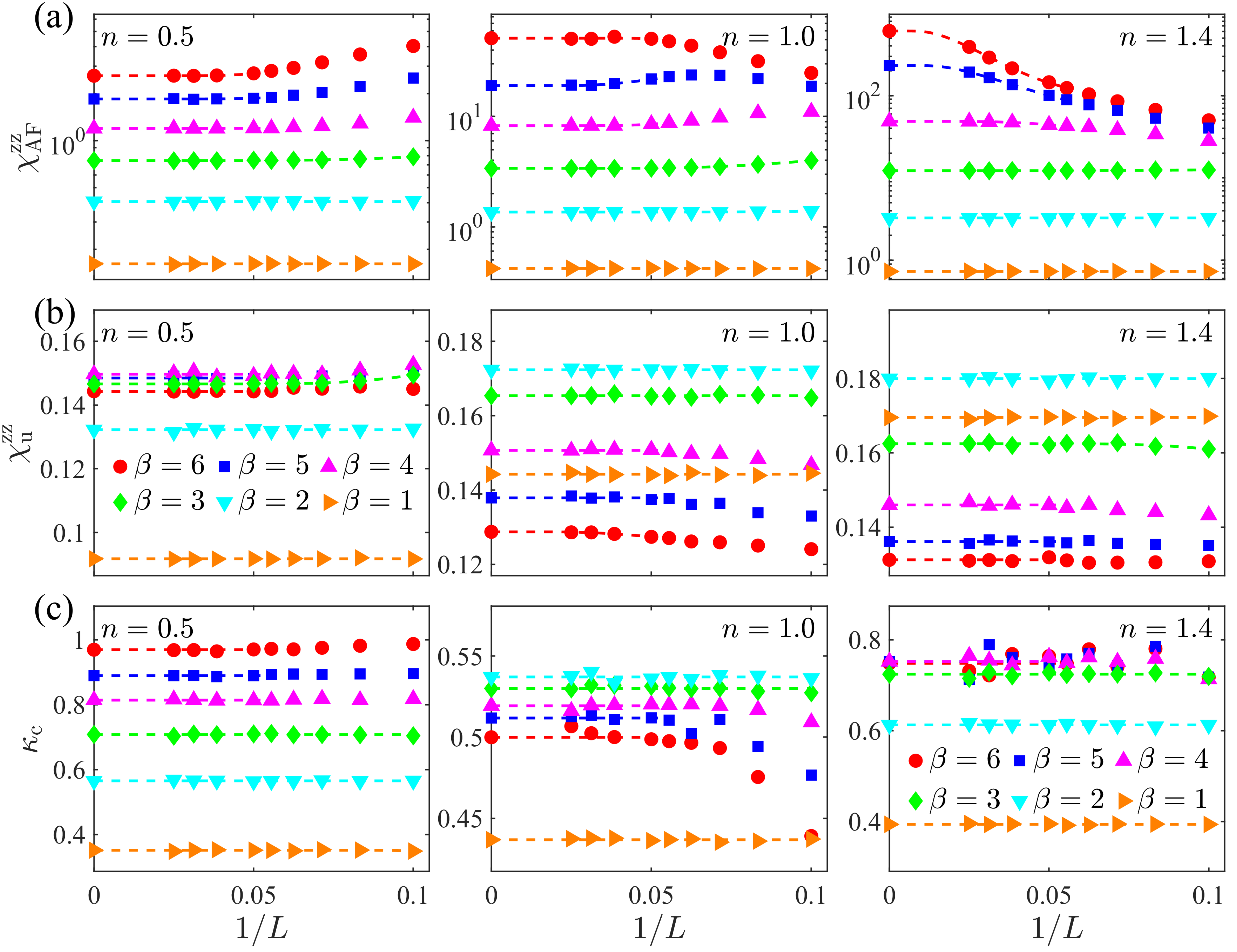}
	\end{center} 
	\caption{\textbf{Finite-size scaling for different electron densities at
			$J=1.0$ and $V=0$.}
		\textbf{a} Finite-size scaling of the zero-momentum antiferromagnetic
		spin correlation $C_{\rm AF}^{zz}(\bm{0})$.
		\textbf{b} Finite-size scaling of the antiferromagnetic spin
		susceptibility $\chi_{\rm AF}^{zz}$.
		\textbf{c} Finite-size scaling of the uniform spin susceptibility
		$\chi_{\rm u}^{zz}$.
		\textbf{d} Finite-size scaling of the charge compressibility
		$\kappa_c$.
		All quantities are plotted as a function of $1/L$ for different
		temperatures $T=1/\beta$ and electron densities $n$.
	}
	\label{figS2}
\end{figure}  

\begin{figure}[htbp]
	\begin{center}
		\includegraphics[width=14cm]{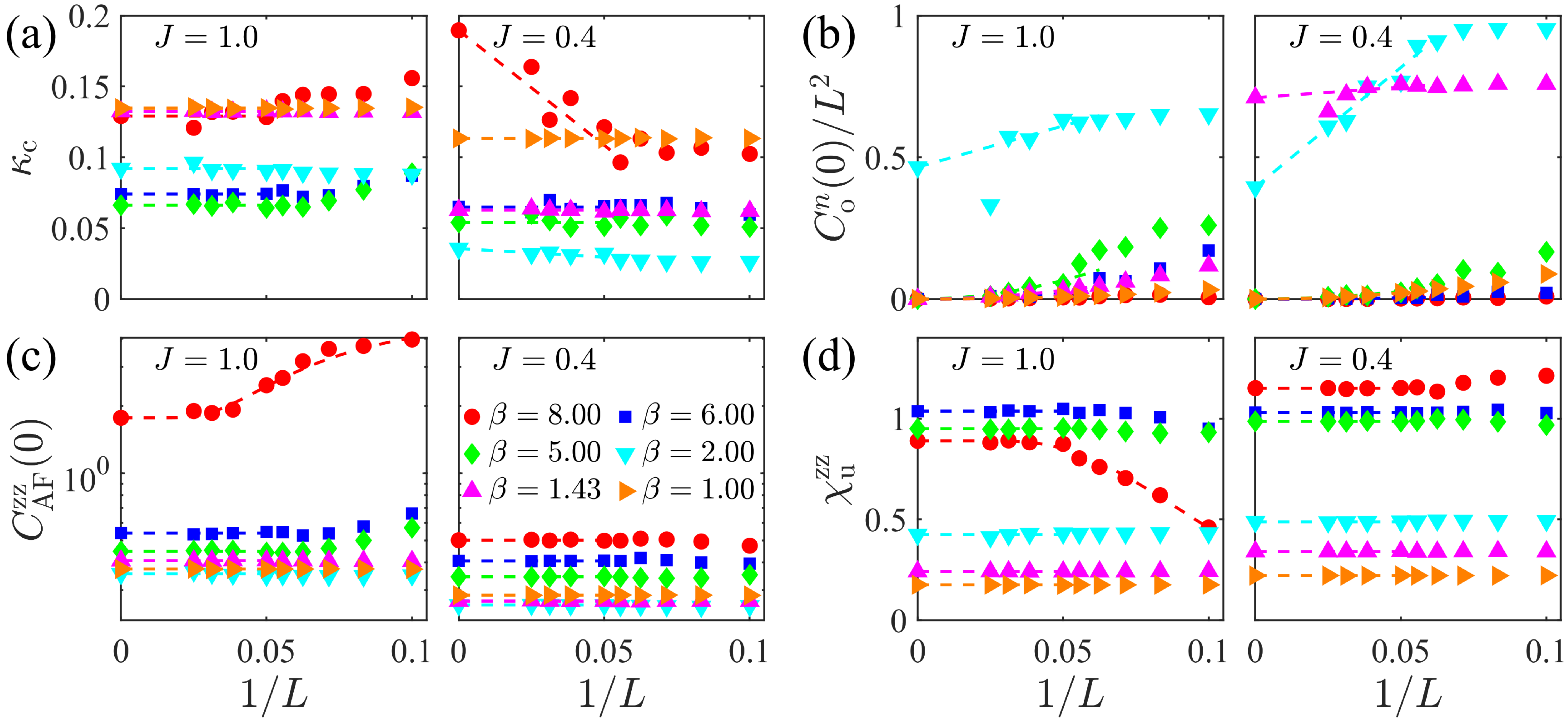}
	\end{center} 
	\caption{\textbf{Finite-size scaling for different superexchange and Coulomb
			interactions.}
		\textbf{a} Finite-size scaling of the charge compressibility
		$\kappa_c$.
		\textbf{b} Finite-size scaling of the zero-momentum antiferromagnetic
		spin correlation $C_{\rm AF}^{zz}(\bm{0})$.
		\textbf{c} Finite-size scaling of the orbital-order structure factor
		$C_{o}^{n}(\bm{0})/L^2$.
		\textbf{d} Finite-size scaling of the uniform spin susceptibility
		$\chi_{\rm u}^{zz}$.
		All quantities are plotted as a function of $1/L$ for different
		temperatures $T=1/\beta$ at $n=1$ and $V=2$.
	}
	\label{figS3}
\end{figure}  

\begin{figure}[htbp]
	\begin{center}
		\includegraphics[width=14cm]{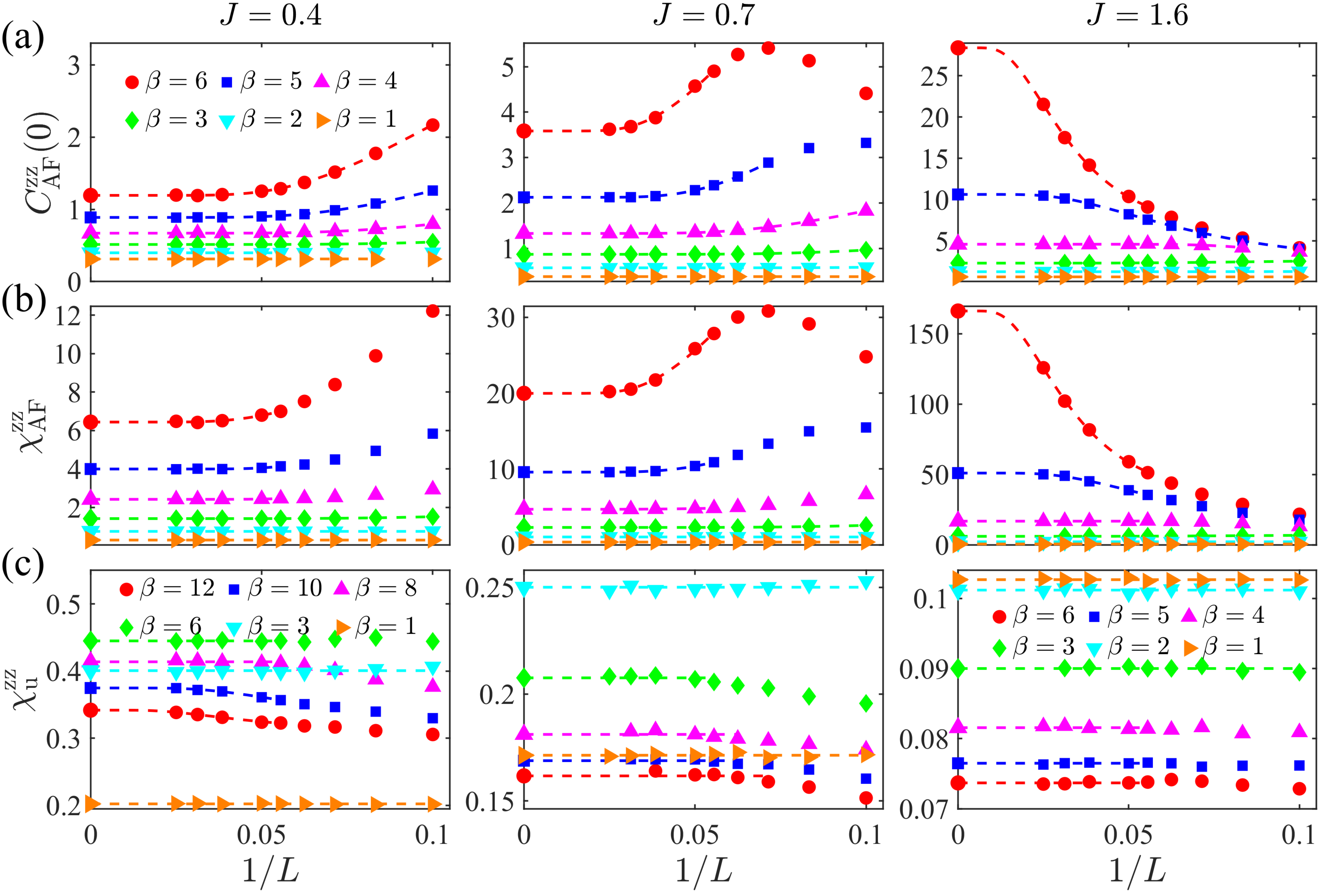}
	\end{center} 
	\caption{\textbf{Finite-size scaling for different antiferromagnetic
			superexchange interactions.}
		\textbf{a} Finite-size scaling of the zero-momentum antiferromagnetic
		spin correlation $C_{\rm AF}^{zz}(\bm{0})$.
		\textbf{b} Finite-size scaling of the antiferromagnetic spin
		susceptibility $\chi_{\rm AF}^{zz}$.
		\textbf{c} Finite-size scaling of the uniform spin susceptibility
		$\chi_{\rm u}^{zz}$.
		All quantities are plotted as a function of $1/L$ for different
		temperatures $T=1/\beta$ at $n=1$ and $V=0$.
	}
	\label{figS4}
\end{figure}  

\section{III. Finite-size scaling of various observables}
We perform finite-size scaling analyses for most physical observables
at different electron densities $n$, superexchange interactions $J$,
and Coulomb interactions $V$, as shown in Figs.~\ref{figS2}, \ref{figS3}, and \ref{figS4}.

We consider system sizes $L=10,~12,~14,~16,~18,~20,~26,~32,$
and $40$ for most temperatures, while the larger size $L=48$ is
used for selected low-temperature calculations.

For the equal-time antiferromagnetic correlation
$C_{\rm AF}^{zz}$ and spin susceptibility
$\chi_{\rm AF}^{zz}$, we perform finite-size scaling using the fitting
function $f(L)=aL\exp(-L/b)+c$.
For the uniform spin susceptibility $\chi_{\rm u}^{zz}$, charge and
orbital correlations $C_{c,o}^{n}(\pi,\pi)$, and 
compressibility $\kappa_c$, we use a polynomial form in $1/L$, $f(L)=\frac{a}{L}+b\left(\frac{1}{L}\right)^2+c$.
For some parameter regimes, only the five or six largest system sizes
are included in the fitting, since smaller system sizes exhibit
different finite-size behaviors and may not accurately represent the
thermodynamic-limit scaling.

\begin{figure}[htbp]
	\begin{center}
		\includegraphics[width=14cm]{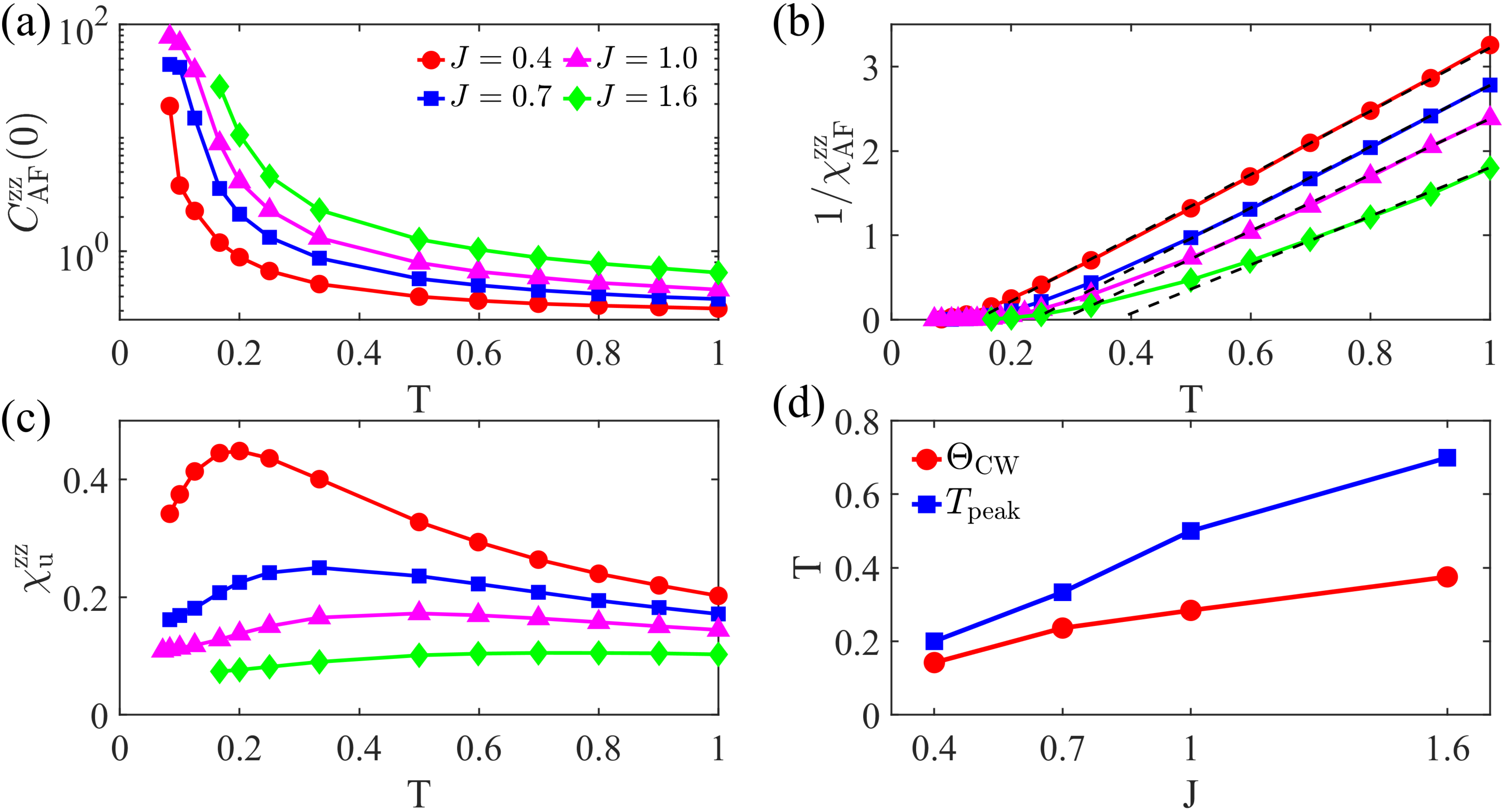}
	\end{center} 
	\caption{\textbf{Properties for different antiferromagnetic superexchange
			interactions.}
		\textbf{a} Temperature dependence of the zero-momentum
		antiferromagnetic spin correlation $C_{\rm AF}^{zz}(\bm{0})$.
		\textbf{b} Temperature dependence of the antiferromagnetic spin
		susceptibility $\chi_{\rm AF}^{zz}$.
		\textbf{c} Temperature dependence of the uniform spin susceptibility
		$\chi_{\rm u}^{zz}$ for different superexchange interactions $J$.
		\textbf{d} Extracted Curie--Weiss temperature $\Theta_{\rm CW}$ from
		panel \textbf{b} and peak position $T_{\rm peak}$ from panel \textbf{c}, both of
		which increase with increasing superexchange interaction $J$. The parameters are $n=1$ and $V=0$.
	}
	\label{figS5}
\end{figure}  

\section{IV. Effect of antiferromagnetic interactions}

As shown in Fig.~\ref{figS5}(a), the altermagnetic correlation is enhanced
with increasing inter-sublattice antiferromagnetic 
interaction $J$. Furthermore, both the extracted Curie--Weiss
temperature $\Theta_{\rm CW}$ and the peak position of the uniform
spin susceptibility $\chi_{\rm u}^{zz}$ increase with $J$, as shown
in Figs.~\ref{figS5}(b)--(d).

\begin{figure}[htbp]
	\begin{center}
		\includegraphics[width=14cm]{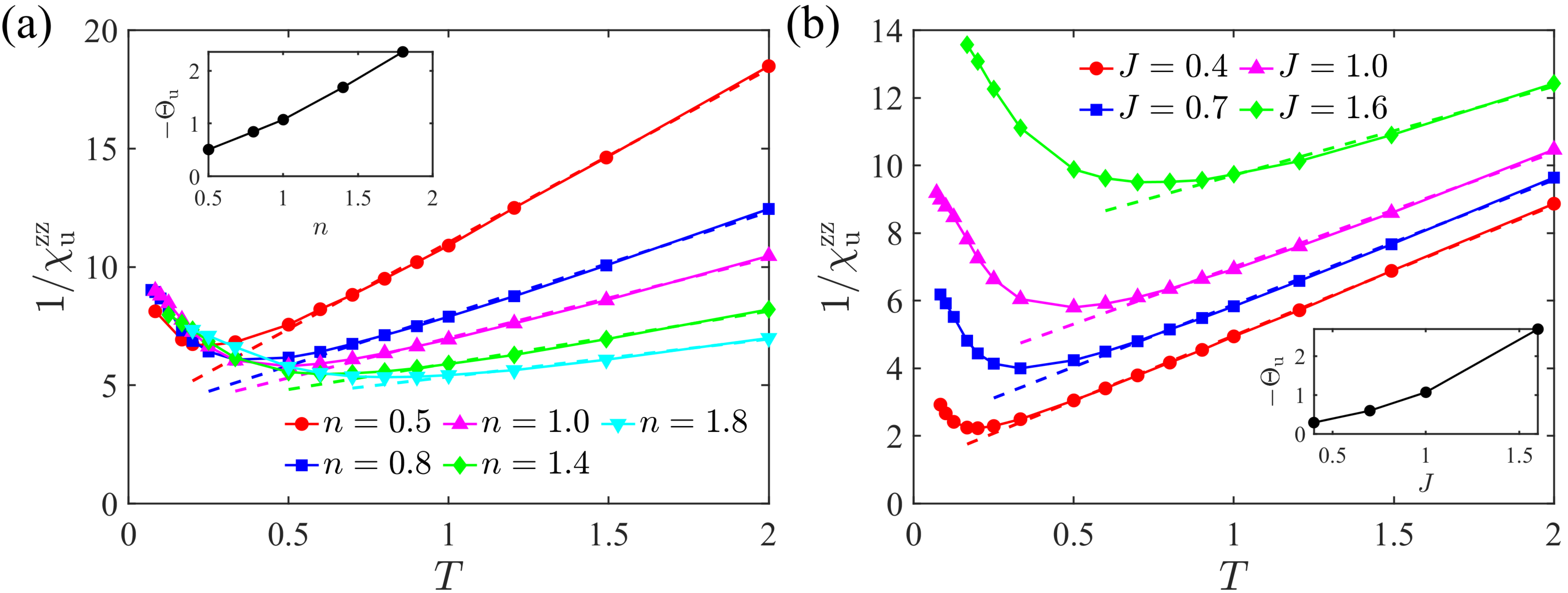}
	\end{center} 
	\caption{\textbf{Curie--Weiss behavior of the uniform spin susceptibility.}
		\textbf{a} Temperature dependence of the inverse uniform spin susceptibility $1/\chi_{\rm u}^{zz}$, together with Curie--Weiss fits, for different electron densities $n$ at $J=1$ and $V=0$.
		\textbf{a} Temperature dependence of $1/\chi_{\rm u}^{zz}$ for different antiferromagnetic interactions $J$ at $n=1$ and $V=0$.
		The insets show the extracted Curie--Weiss temperature scale $-\Theta_{\rm u}$.	
	}
	\label{figS6}
\end{figure}  

Additionally, the inverse uniform spin susceptibility $1/\chi_{\rm u}^{zz}$ also exhibits Curie--Weiss behavior above $T_{\rm peak}$ for different electron densities $n$ and antiferromagnetic interactions $J$, following $1/\chi_{\rm u}^{zz}\propto T-\Theta_{\rm u}$, as shown in Fig.~\ref{figS6}.
The extracted Weiss temperature scale $-\Theta_{\rm u}$ is substantially larger than both $T_{\rm peak}$ and $\Theta_{\rm CW}$.

\begin{figure}[htbp]
	\begin{center}
		\includegraphics[width=14cm]{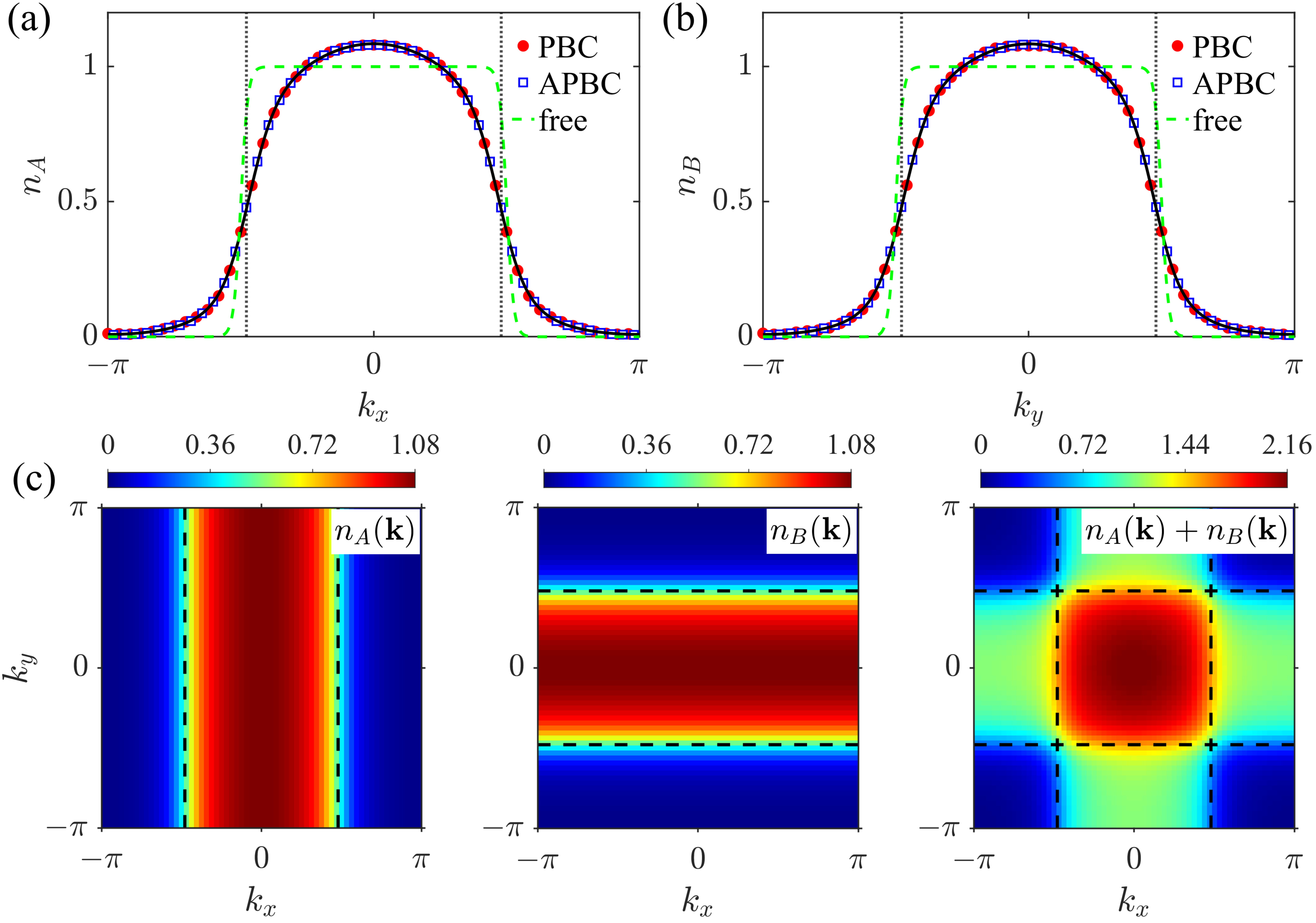}
	\end{center} 
	\caption{\textbf{Electron momentum distributions at $J=1$, $n=1$,
			and $\beta=12$.}
		\textbf{a} Momentum distribution of electrons on sublattice A
		as a function of $k_x$ under periodic boundary conditions (PBC)
		and antiperiodic boundary conditions (APBC).
		\textbf{b} Momentum distribution of electrons on sublattice B
		with $k_y$ under PBC and APBC.
		The green dashed lines in panels \textbf{a} and \textbf{b} represent the
		corresponding momentum distributions of noninteracting electrons.
		\textbf{c} Sublattice-resolved electron momentum distributions
		in momentum space, where the dark dashed lines indicate the
		extracted Fermi surfaces from \textbf{a},\textbf{b}. The data are collected at $L=40$.
	}
	\label{figS7}
\end{figure}  

\section{V. Electron momentum distribution}

\begin{figure}[htbp]
	\begin{center}
		\includegraphics[width=14cm]{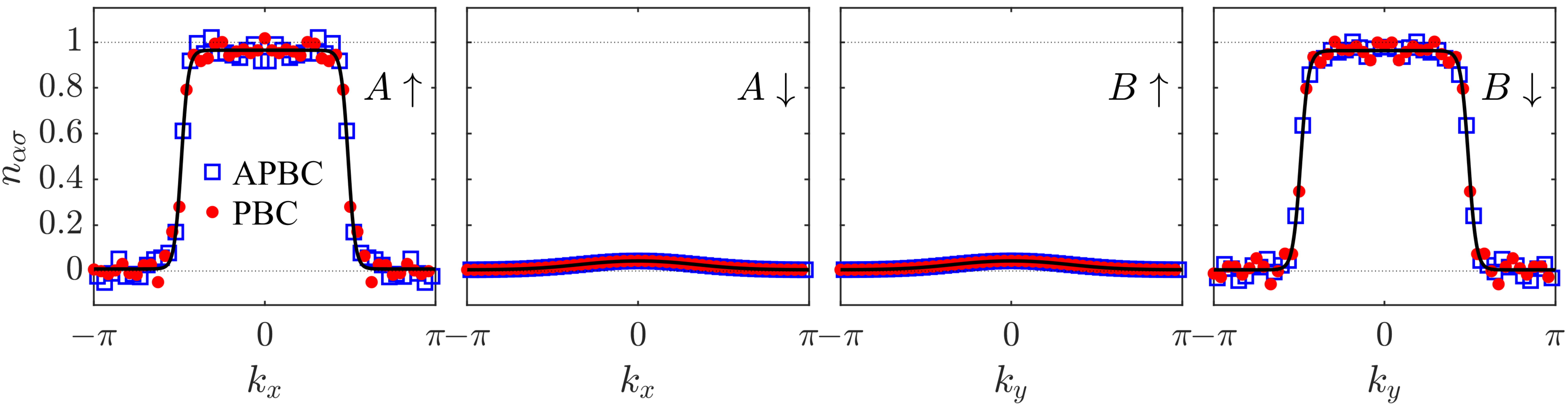}
	\end{center} 
	\caption{\textbf{Spin- and sublattice-resolved electron momentum distributions.}
		Momentum distributions of electrons on the A and B sublattices
		for different spin components under periodic boundary conditions
		(PBC) and antiperiodic boundary conditions (APBC).
		The parameters are $J_z=1$, $J_{xy}=0.5$, $n=1$, $\beta=10$ and $L=48$ at $h_s\rightarrow0$.
	}
	\label{figS8}
\end{figure}  

We can examine the sublattice-dependent electron momentum distribution, defined as
$n_{\alpha}(\bm{k})=\sum_{\sigma}
\langle c_{\bm{k},\alpha,\sigma}^{\dagger}
c_{\bm{k},\alpha,\sigma}\rangle$,
where $c_{\bm{k},\alpha,\sigma}$ is the Fourier transform of
$c_{i,\alpha,\sigma}$.
Figure~\ref{figS7} shows the sublattice-dependent electron momentum distribution
$n_{A,B}$ for $n=1$ and $J=1$ at a low temperature
$T=1/\beta=1/12$.

For comparison, we present the results obtained using periodic
boundary conditions (PBC) and antiperiodic boundary conditions
(APBC), together with the noninteracting free-electron results
(free). Compared with the noninteracting case, the electron
momentum distribution in the interacting system exhibits
a broader profile, indicating that electronic correlations
smear out the sharp momentum-space occupation features
characteristic of free electrons. It should arise from quantum fluctuations rather than solely from thermal fluctuations. In addition, the Fermi surface can be identified from the
rapid variations in $n_A(k_x)$ and $n_B(k_y)$ along the $k_x$ and $k_y$ directions, respectively.

We further investigate the spin-resolved electron momentum
distribution $n_{\alpha\sigma}$ at $J_z=1$, $J_{xy}=0.5$, and $n=1$ for
$\beta=10$ in the limit of $h_s\rightarrow0$ with $L=48$, as shown in Fig.~\ref{figS8}.
The momentum distribution of spin-up electrons on sublattice A
along the $k_x$ direction is related to that of spin-down
electrons on sublattice B along the $k_y$ direction through
the combined $C_{4z}\mathcal{T}$ symmetry.
These two spin-sublattice components dominate the electron
momentum distribution, revealing the characteristic
spin-sublattice locking and rotational symmetry of
the altermagnetic state.

\begin{figure}[htbp]
	\begin{center}
		\includegraphics[width=14cm]{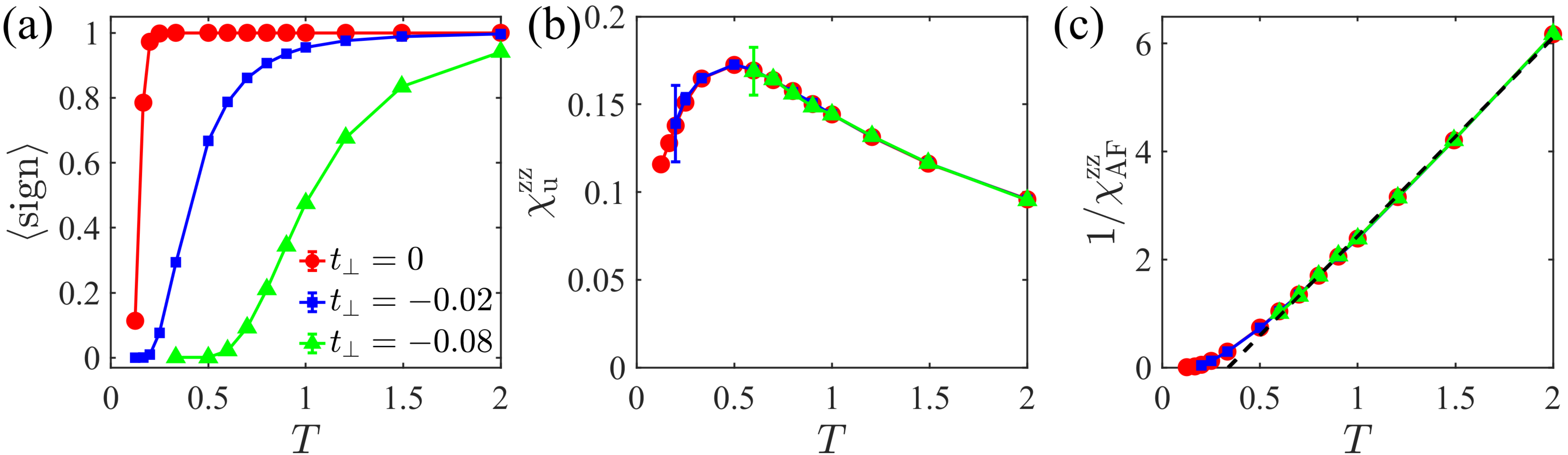}
	\end{center} 
	\caption{\textbf{Effect of weak transverse hopping $t_{\perp}$.}
		\textbf{a} Temperature dependence of the average sign $\langle {\rm sign}\rangle$ for $t_{\perp}=0,~-0.02$ and $-0.08$.
		\textbf{b} Temperature dependence of the uniform spin susceptibility $\chi_{\rm u}^{zz}$ for $t_{\perp}=0$,~$-0.02$ and $-0.08$.
		\textbf{c} Temperature dependence of the inverse antiferromagnetic spin susceptibility $1/\chi_{\rm AF}^{zz}$.
		All data are obtained at $J=1$, $V=0$, $n=1$, and $L=32$. For the simulations with finite transverse hopping, the number of Monte Carlo measurement steps is increased by a factor of four compared with that in the sign-problem-free case.
	}
	\label{figS9}
\end{figure}  

\section{VI. Effect of weak transverse hopping}

In our simulations, we initially consider the quasi-one-dimensional hopping limit, in which the A sublattice has hopping only along the $x$ direction, while the B sublattice has hopping only along the $y$ direction. In realistic materials, however, the Se atoms located below the V--O plane can introduce additional transverse hopping contributions: along the $y$ direction for the A sublattice and along the $x$ direction for the B sublattice. These contributions can be incorporated into the model through $-t_{\perp}\sum_{i\sigma}\left(
c^{\dagger}_{i+\hat{y},A,\sigma}c_{i,A,\sigma}
+c^{\dagger}_{i+\hat{x},B,\sigma}c_{i,B,\sigma}
+{\rm h.c.}\right)$.

For $t_{\perp}=0$, the hopping terms are free of the sign problem
by imposing boundary conditions: periodic boundary
conditions for chains containing an odd number of electrons and
antiperiodic boundary conditions for chains containing an even
number of electrons, together with an appropriate ordering of
electrons along each chain. However, when a finite transverse
hopping $t_{\perp}$ is introduced, the particle number on each
individual row or column is no longer conserved. Consequently,
the parity-dependent boundary conditions can no longer be
consistently applied to individual chains and therefore lose
their ability to mitigate the sign problem associated with
the hopping processes.

We therefore impose periodic boundary conditions and increase
the number of Monte Carlo sweeps by a factor of four to
investigate the effects of finite transverse hopping $t_{\perp}$. As shown in Fig.~\ref{figS9}(a), the average sign decreases as the temperature is lowered. At $J=1$, $n=1$, and $L=32$, the sign problem becomes more severe at low temperatures for $t_{\perp}=-0.08,~-0.02$ than for $t_{\perp}=0$. In particular, at the lowest temperatures considered, $\beta=6$ and $8$, the Monte Carlo measurements for $t_{\perp}=-0.02,~-0.08$ become statistically unreliable due to the severe sign problem. Therefore, these data are omitted from Figs.~\ref{figS9}(b) and (c).

The effects of weak transverse hopping $t_{\perp}$ are relatively small. As shown in Fig.~\ref{figS9}(b), the uniform spin susceptibility $\chi_{\rm u}^{zz}$ exhibits an almost identical broad peak around $T\approx 0.5$ for $t_{\perp}=0$ and $-0.02$. Similarly, the inverse antiferromagnetic spin susceptibility $1/\chi_{\rm AF}^{zz}$ exhibits nearly identical Curie--Weiss behavior for these $t_{\perp}$, as shown in Fig.~\ref{figS9}(c). The characteristic temperatures at $t_{\perp}=-0.02$ extracted from these two quantities, namely the peak position $T_{\rm peak}$ and the Curie--Weiss temperature $\Theta_{\rm CW}$, respectively, are also consistent with those obtained from the sign-problem-free simulations at $t_{\perp}=0$. These results suggest that weak transverse hopping has only a minor effect on the magnetic correlations and the formation of altermagnetism.

\end{appendix}

\end{document}